\pdfoutput=1
\documentclass{article}

\usepackage{array}
\usepackage[utf8]{inputenc}
\usepackage{listings}
\usepackage{fancyhdr}
\usepackage{lastpage}
\usepackage{float}
\usepackage{placeins}
\usepackage{url}
\usepackage{xcolor}
\usepackage{hyperref}
\usepackage{xurl}
\usepackage{nameref}
\usepackage{enumitem}
\usepackage{adjustbox}
\usepackage{amssymb}
\usepackage{amsthm}
\usepackage{amsmath}
\usepackage{mathtools}
\usepackage{algorithm}
\usepackage{algpseudocode}
\usepackage{algcompatible}
\usepackage[numbers,round,sort&compress]{natbib}

\usepackage{tikz}
\usepackage{pgfplots}
\usepackage{textcomp}
\usepackage{subcaption}
\usepackage{fontawesome5}
\usepackage{tabularx}
\usepackage{multirow}
\usepackage{booktabs}
\usepackage{longtable}
\usepackage{lscape}
\usepackage[none]{hyphenat}

\graphicspath{{figures/}}
\hyphenchar\font=-1 
\usepackage[margin=1.2truein]{geometry} 
\makeatletter
\renewcommand{\@seccntformat}[1]{}
\makeatother

\hypersetup{
    colorlinks=true,
    linkcolor=red,
    urlcolor=red,
    citecolor=red,
    pdftitle={From Capacity Frontiers to Operating Rates in Complex Networks},
    pdfauthor={Nicholas Kunz, H. Oliver Gao}
}

\usetikzlibrary{
    shapes,
    arrows,
    arrows.meta,
    positioning,
    backgrounds,
    shapes.multipart,
    calc
}

\tikzset{
    block/.style={draw, fill=white, rectangle, minimum height=48pt, minimum width=48pt},
    round/.style={draw, fill=white, circle},
    sum/.style={draw, fill=white, circle, node distance=2cm},
    input/.style={coordinate},
    output/.style={coordinate},
}

\pgfplotsset{compat=newest}

\definecolor{codegreen}{rgb}{0,0.6,0}
\definecolor{codegray}{rgb}{0.5,0.5,0.5}
\definecolor{codepurple}{rgb}{0.58,0,0.82}
\definecolor{backcolour}{rgb}{0.95,0.95,0.92}

\lstdefinelanguage{python}{
    basicstyle=\ttfamily\footnotesize,
    breaklines=true,                 
    captionpos=b,                    
    tabsize=2
}

\lstdefinelanguage{json}{
    basicstyle=\ttfamily\footnotesize,
    showstringspaces=false,
    keywordstyle=\color{blue},
    stringstyle=\color{black},
    string=[s]{"}{"}
}

\lstdefinestyle{sql}{
    language=SQL,
    basicstyle=\ttfamily\footnotesize,
    keywordstyle=\color{blue}\bfseries,
    identifierstyle=\color{black},
    stringstyle=\color{red},
    commentstyle=\color{green},
    morecomment=[l]{--},
    morecomment=[s]{/*}{*/}
}

\begin{document}
\title{From Capacity Frontiers to Operating Rates\\in Complex Networks}
\author{
    Nicholas Kunz \href{https://orcid.org/0000-0002-3218-2131}{\includegraphics[scale=0.09]{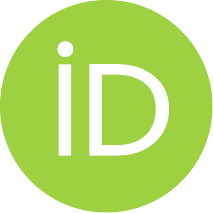}}$^{\textbf{*}}$
    \hspace{2mm}
    H. Oliver Gao \href{https://orcid.org/0000-0002-7861-9634}{\includegraphics[scale=0.09]{orcid.pdf}}\\
    {\small\textit{Corresponding Author}$^{\textbf{*}}$}\\~\\
    Systems Engineering, Cornell University\\
    Ithaca, NY 14853
}
\date{\today}
\maketitle
\thispagestyle{fancy}

\begin{abstract}
\noindent
    From metabolism to messaging, traffic to trade, complex networks typically operate well below their empirical limits. Estimating operating rates traditionally requires domain-specific knowledge. We demonstrate that a wide range of complex networks share a generally consistent separation between capacity and typical activity. We formalize this regularity by proposing Structural Capacity Theory Frontier Anchored Rates (SCT-FAR), an operating rate estimator built on Structural Capacity Theory (SCT). The capacity frontier, an empirical upper bound on the maximum rate, is lowered log-additively by Extreme Value Theory (EVT) calibration and learned utilization. Across operating rates that span nearly 6 orders of magnitude (${\sim}$730,000$\times$), overdispersed estimators trained on one set of domains estimate every expected operating rate in entirely different domains within a factor of 3. Frontier anchoring removes most of the variation that an estimator must explain before it is trained. Prediction quality is equivalent across resampling regimes, yet degrades when the frontier is removed, replaced, or reassigned across systems. These findings support the capacity frontier as a generalizable reference point that describes how network capacity informs typical activity across otherwise unrelated systems.
\end{abstract}

\begin{quotation}
\end{quotation}
\vspace{8pt}

\begingroup
\renewcommand{\abstractname}{Significance}
\begin{abstract}
\noindent
    Networked systems rarely operate near their limits. Seismic detection systems, pollination networks, and online marketplaces all exhibit typical activity well below their peaks. That distance is traditionally measured one field at a time and activity from one system usually reveals little about another. Here, we demonstrate that when a network's capacity is estimated from its structure and dynamics, typical activity across a wide range of disciplines sits at a regular distance beneath it. This regularity allows researchers and practitioners to use cross-disciplinary evidence to estimate expected operating rates in complex networks.
\end{abstract}
\endgroup
\clearpage

\vspace{1em}
\phantomsection
\label{sec:intro}
Operating rates are a defining feature of complex networks. Understanding them is important because the rate at which networks typically operate relative to their limits governs throughput, delays, and exposure to cascading failures \citep{ref35,ref183,ref152,ref150,ref158,ref161}. For example, a biological network sustains metabolic rates far below the peaks it can reach \citep{ref155,ref156,ref157,ref163,ref175,ref164}. A communications network only carries a small share of the traffic it can support as demand fluctuates \citep{ref153,ref154,ref113,ref110,ref165,ref10,ref160,ref159}. Although it is known that typical activity in a network sits below its capacity, understanding \textit{how far} traditionally requires domain-specific knowledge \citep{ref151,ref135,ref162,ref79}. Whether or not the separation between network capacity and typical activity has a common regularity across domains is still an open question \citep{ref13,ref14,ref15,ref122}. Measuring that separation requires a shared reference point.

In the previous examples, network capacity forms the ceiling that a dynamical process operates beneath \citep{ref06,ref15,ref35,ref122}. Network structure and dynamical processes shape metabolic scaling \citep{ref124,ref17,ref126,ref125}, urban activity \citep{ref18,ref121}, fluctuation scaling \citep{ref13,ref14,ref127}, traffic and mobility \citep{ref01,ref133,ref171,ref128,ref24,ref166,ref35}, and resilience \citep{ref15,ref16,ref129,ref130}. Scaling laws and dynamical models describe typical activity, but only hold within a narrow class of systems or when the underlying process is specified \citep{ref06,ref134,ref132,ref131}. By contrast, frontier analysis separates an attainable limit from realized activity without a mechanism \citep{ref103,ref19,ref20,ref21,ref169}, but only compares systems with shared inputs and outputs \citep{ref170,ref23,ref185}. We contend that without shared dynamics or units, typical activity is best understood through the relationship between each network's capacity and how fully that capacity is utilized.

We propose Structural Capacity Theory Frontier Anchored Rates (SCT-FAR) to estimate expected operating rates from this relationship. SCT-FAR builds on Structural Capacity Theory (SCT), where a Network Substrate Structured System (N3S) couples a fixed network substrate, an observable dynamical process, and a measurable maximum rate constrained by a common capacity frontier \citep{ref122}. We extend the estimation task from the maximum rate $r_{\max}$ to the expected rate $\bar{r} = M/L$, where $M$ is the total event count across $L$ intervals (Eqs.~\ref{eq:expected} and~\ref{eq:totals}). SCT-FAR posits that expected operating rates from any N3S are comparable when measured from the SCT frontier.

We estimate expected operating rates as a log-additive distance beneath the capacity frontier \citep{ref19,ref21,ref23}. Extreme Value Theory (EVT) connects maxima to dispersion and the number of observations beneath them \citep{ref136,ref137,ref58,ref179,ref123}, while count-based Generalized Linear Models (GLM) learn the remaining utilization \citep{ref138,ref177,ref178}. Each system's network substrate $G$ and dynamical process $S$ supply the frontier estimate $\widehat{y}^*$, the EVT statistic $e$, and 6 standardized utilization features $u'$. The estimator $\ln \widehat{r} = \min\{\widehat{y}^* - e + g(u'),\, \widehat{y}^*\}$ (Eq.~\ref{eq:far}) adjusts the frontier by EVT calibration and the learned utilization beneath capacity to estimate the log-transformed expected operating rate $y = \ln(1 + \bar{r})$ (Eq.~\ref{eq:expected}). The formulation is strictly empirical. It shifts the task from estimating the full scale of a network's operating rate to estimating how much of its capacity is utilized.

We evaluate whether this formulation supports an accurate, transferable, consistent, decomposable, and persistent estimate of expected operating rates. We found that frontier anchoring outperformed unanchored estimation on out-of-sample systems. Frontier-anchored overdispersed estimators placed all 25 systems from withheld domains within a factor of 3 of their observed rates with equivalent performance using Leave-One-Group-Out Cross-Validation (LOGO-CV) and repeated $k$-Fold Cross-Validation ($k$-Fold-CV). GLM estimators with distinct variance assumptions ordered systems consistently with their observed rates, while overdispersed estimators agreed closely in accuracy. Anchoring to the frontier removed most of the variation in the target before any operating rate estimator was trained. The 4 component ablations demonstrated that the frontier provided the scale of typical activity, while EVT calibration and learned utilization refined the estimate. The 3 substitution procedures that deliberately replaced the decomposition, the frontier, or the correspondence between systems and their frontiers degraded prediction quality. Finally, the advantage over unanchored estimation persisted when process measurements preceded the target rate.
\clearpage

\section*{Results}
\phantomsection
\label{sec:results}

\subsection*{Accuracy Across Scales}
\label{sub-sec:accuracy}
The scale of expected operating rates varied widely across the corpus (\textit{SI Appendix}, Tables~\ref{tab:si-corpus} and~\ref{tab:si-rates}). The corpus of 25 systems contained 5 broad domains: Earth \& Physical Sciences, Life Sciences \& Medicine, Technology \& Information, Trade \& Institutions, and Transportation \& Infrastructure. Each of the 5 broad domains contained 5 individual disciplines. Expected operating rates ranged from 0.89 to 649,636.89 observations per day, spanning nearly 6 orders of magnitude (${\sim}$730,000$\times$). These rates reached 6\% to 83\% of their corresponding maxima. Given the wide-ranging scales across the corpus, a single estimator had to recover rates that differed in both scale and utilization.

\begin{figure}[H]
\centering
\includegraphics[width=\linewidth]{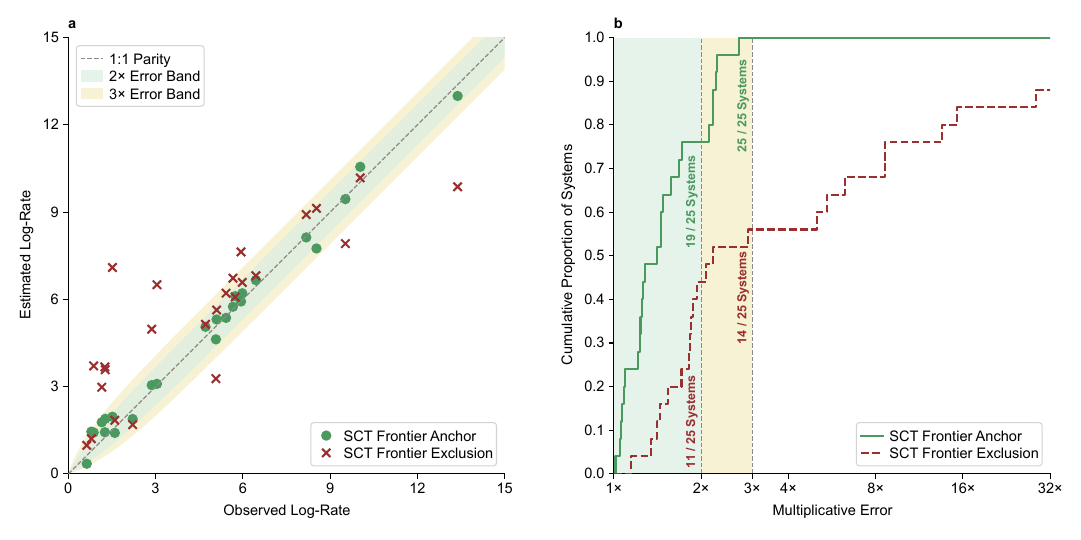}
\caption{
    Estimation-observation agreement and multiplicative error. Out-of-sample Negative Binomial estimation under domain-level LOGO-CV across 25 systems. \textbf{a}. Observed versus estimated log-rates using SCT-FAR (SCT Frontier Anchor, green circles) and unanchored estimation (SCT Frontier Exclusion, red crosses) relative to parity (diagonal gray dashed line). Green and yellow shading mark 2$\times$ and 3$\times$ multiplicative error, defined on the original rate scale. \textbf{b}. Empirical cumulative distributions of multiplicative error using SCT-FAR (green solid trace) and unanchored estimation (red dashed trace). Vertical dashed lines and shading mark 2$\times$ (green) and 3$\times$ (yellow) error, and annotations report the number of systems within each threshold.
}
\label{fig:agreement}
\end{figure}

Frontier anchoring estimated all 25 operating rates within a factor of 3 (Fig.~\ref{fig:agreement}). Estimates were evaluated across withheld domains (\nameref{sub-sec:transfer}; \nameref{sec:resampling}) and across 3 GLM estimators (\nameref{sub-sec:consensus}; \nameref{sec:utilization}). Unanchored estimation used the same GLM and the same 6 utilization features without the frontier (\nameref{sec:far}). Error was measured using the Mean Absolute Error (MAE) of log-transformed rates and the Geometric Mean Multiplicative Error (GMME) on the original rate scale, where a factor of 1 indicates perfect agreement (\nameref{sec:performance-metrics},~Eqs.~\ref{eq:mae} and~\ref{eq:gmme}). Under Negative Binomial estimation, anchoring reduced MAE from 1.45 to 0.32 and GMME from 4.72 to 1.47.

\clearpage

The number of systems within a factor of 2 increased from 11/25 to 19/25 and within a factor of 3 from 14/25 to 25/25 (Fig.~\ref{fig:agreement}b). Among the 25 systems, 3 unanchored estimates erred by more than a factor of 32, including a 33.64$\times$ underestimate of activity on Wikipedia mathematics pages, which was the highest rate in the corpus. The largest unanchored error was a 337.21$\times$ overestimate of the adverse event reporting rate. The frontier-anchored errors were factors of 1.48 and 1.72, and the largest error across all 25 systems was a factor of 2.70 (\textit{SI Appendix}, Table~\ref{tab:si-estimates}). Frontier anchoring therefore bounded multiplicative error across widely separated scales.

\subsection*{Transfer Across Domains}
\label{sub-sec:transfer}
\begin{figure}[H]
\centering
\includegraphics[width=\linewidth]{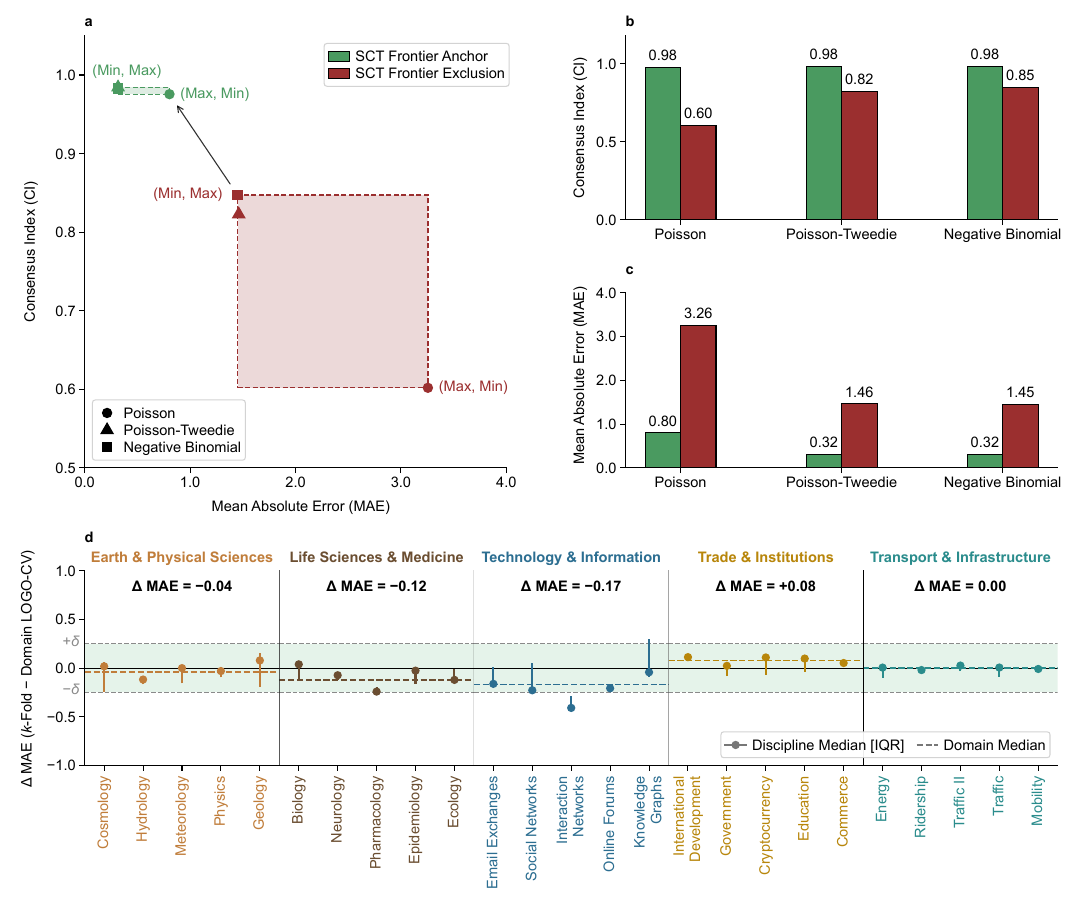}
\caption{
    Prediction quality of frontier-anchored operating rates. Expected operating rates for 25 systems in 5 broad domains predicted by 3 GLM estimators using SCT-FAR (SCT Frontier Anchor, green) and unanchored estimation (SCT Frontier Exclusion, red). \textbf{a}. Mean Absolute Error (MAE) by Consensus Index (CI) under domain-level LOGO-CV. Marker shapes identify Poisson (circle), Poisson-Tweedie (triangle), and Negative Binomial (square) estimation. Shaded rectangles span coordinate-wise ranges across estimators for each regime (dashed outlines) with labeled (Min, Max) and (Max, Min) corners, and the arrow connects unanchored to SCT-FAR Negative Binomial estimation. \textbf{b}. GLM by CI under domain-level LOGO-CV. \textbf{c}. GLM by MAE under domain-level LOGO-CV. \textbf{d}. Paired differences in absolute log-rate error between repeated $k$-Fold-CV, averaged over 30 repetitions, and domain-level LOGO-CV using SCT-FAR. Markers with vertical intervals exhibit discipline medians and interquartile ranges across 3 estimators and 2 random resampling regimes (domain-color intervals), dashed horizontal lines exhibit domain medians across disciplines, estimators, and random resampling regimes (domain-color dashed lines), and the horizontal shading is the equivalence margin ($\pm\delta_{\mathrm{MAE}}$, green shaded band). Annotations report (\textbf{b}) GLM CI, (\textbf{c}) GLM MAE, and (\textbf{d}) domain $\Delta\mathrm{MAE}$.
}
\label{fig:quality}
\end{figure}

A frontier-anchored estimator trained without a given domain estimated the operating rates of that domain's disciplines within a factor of 3 (Fig.~\ref{fig:quality}; \textit{SI Appendix}, Tables~\ref{tab:si-estimates} and~\ref{tab:si-quality}). Under domain-level LOGO-CV, the anchored rate estimator was trained on 4 of the 5 broad domains and evaluated on the 5 individual disciplines in the withheld domain (\nameref{sec:resampling}). Under Negative Binomial estimation, MAE ranged from 0.17 to 0.46 across the 5 withheld domains using frontier-anchored estimation, compared with 0.67 to 2.21 under unanchored estimation (\nameref{sec:inference}). GMME ranged from 1.28 to 1.62, compared with 2.07 to 10.86, and estimation-observation consensus ranged from 0.88 to 1.00, compared with 0.58 to 0.95. Estimation-observation consensus was measured using the Consensus Index (CI) --- the bounded $[0, 1]$ geometric mean of global rank agreement, high-rate overlap, and non-linear dependence (\nameref{sec:performance-metrics},~Eq.~\ref{eq:ci}). All 5 disciplines were estimated within a factor of 3 in every withheld domain, compared with 1/5 to 5/5 under unanchored estimation. Frontier anchoring improved consensus and accuracy in all 15 estimator-by-domain comparisons. Each withheld discipline supplied its own graph invariants, process signatures, and series length, while its expected and maximum rates did not enter training. It tested domain transfer by out-of-sample training in order to establish generalization.

A frontier-anchored estimator trained without a given discipline also accurately estimated that discipline's operating rate. Withholding a single discipline tested generalization similarly to domain-level LOGO-CV, but at a finer resolution. Under discipline-level LOGO-CV, the anchored rate estimator was trained on 24 of the 25 disciplines and evaluated on the one that was withheld, effectively Leave-One-Out Cross-Validation (LOO-CV). Under Negative Binomial estimation, MAE decreased from 1.55 to 0.26 and GMME from 5.18 to 1.39, with 21/25 systems within a factor of 2 and all 25 within a factor of 3. Under $5$-Fold-CV and $10$-Fold-CV, systems were withheld at random irrespective of their domain. Negative Binomial estimation-observation consensus was 0.98 using frontier-anchored estimation in all 4 resampling regimes, compared with 0.80 to 0.87 under unanchored estimation. MAE ranged from 0.26 to 0.35, compared with 1.44 to 1.56, and GMME ranged from 1.39 to 1.51, compared with 4.71 to 5.29. The frontier-anchored estimator therefore generalized nearly as well to an entire withheld domain as to a single withheld discipline.

Anchoring to the frontier achieved equivalent performance across resampling regimes (\textit{SI Appendix}, Table~\ref{tab:si-transfer-equivalence}). Random $k$-Fold-CV was repeated 30 times and averaged across repetitions to reduce dependence on any single seeded fold. Paired differences were computed by subtracting domain-level LOGO-CV results from those of each comparison regime. Median paired differences in estimation-observation consensus were below 0.01 in magnitude for all 3 comparisons. Median paired differences in MAE were $-0.08$ for discipline-level LOGO-CV, $-0.05$ for repeated $5$-Fold-CV, and $-0.03$ for repeated $10$-Fold-CV (Fig.~\ref{fig:quality}d), where negative values indicate lower error than domain-level LOGO-CV. Paired Wilcoxon Two One-Sided Tests (TOST) across 15 estimator-by-domain comparisons supported equivalence within the empirically derived margins ($\delta_{\mathrm{CI}} = 0.01$ and $\delta_{\mathrm{MAE}} = 0.25$, all Holm-adjusted $p \leq 0.011$; \nameref{sec:inference}). Root Mean Squared Error (RMSE) and GMME were equivalent within their margins (all Holm-adjusted $p < 0.001$). Domain generalization therefore did not depend on any single resampling regime.

\subsection*{Consensus Across Estimators}
\label{sub-sec:consensus}
Frontier anchoring was consistent across GLM estimators (Fig.~\ref{fig:quality}a--c; \textit{SI Appendix}, Table~\ref{tab:si-quality}). The learned utilization was trained using Poisson, Poisson-Tweedie, and Negative Binomial estimators on the same calibrated frontier and the same 6 standardized utilization features. Only the estimators differed by their count variance assumptions (\nameref{sec:utilization}). Under domain-level LOGO-CV, CI increased from 0.85 to 0.98 for Negative Binomial, from 0.82 to 0.98 for Poisson-Tweedie, and from 0.60 to 0.98 for Poisson estimation. Across the 3 anchored estimators, rescaled Spearman rank correlation ($\rho_s^{+}$) ranged from 0.98 to 0.99, Rank-Biased Overlap (RBO) from 0.96 to 0.97, and distance correlation ($\mathrm{dCor}$) was 0.99, simultaneously supporting rank agreement, high-rate overlap, and non-linear dependence. Both overdispersed GLM estimators resulted in an MAE of 0.32, RMSE of 0.38, and GMME of 1.47. Equidispersed Poisson estimation was less accurate, resulting in an MAE of 0.80, RMSE of 0.93, and GMME of 2.46. Across all 12 combinations of GLM and resampling regimes, CI ranged from 0.97 to 0.99 using frontier-anchored estimation, compared with 0.60 to 0.87 under unanchored estimation. In all 12 combinations, frontier anchoring reduced MAE by 74\% to 84\%. The 2 overdispersed estimators resulted in lower rate error than Poisson estimation, but most importantly, the performance advantages of frontier anchoring did not depend on any single estimator.

\begin{figure}[H]
\centering
\includegraphics[width=\linewidth]{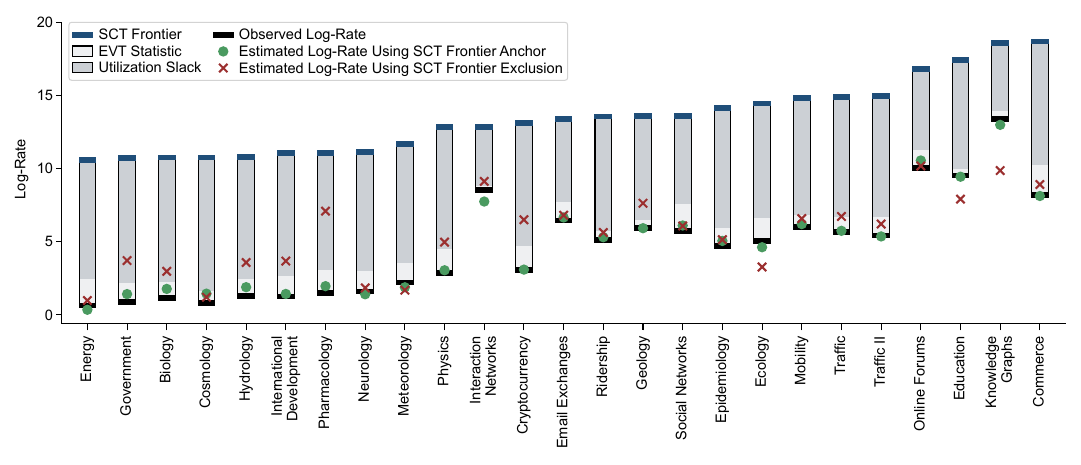}
\caption{
    Decomposition of the slack. Out-of-sample Negative Binomial estimation under domain-level LOGO-CV across 25 systems, labeled by discipline and ordered by the estimated capacity frontier. Stacked bars exhibit the observed log-rate $y$ (black segment, bottom), the EVT statistic $e$ (light gray segment), the utilization slack $\tilde{y}$ (dark gray segment), and the SCT frontier estimate $\widehat{y}^*$ (blue segment, top). Markers exhibit estimated log-rates using SCT-FAR (SCT Frontier Anchor, green circles) and unanchored estimation (SCT Frontier Exclusion, red crosses). The expected operating rate $\bar{r} = M/L$ is the total count divided by the number of intervals. The frontier is estimated from all 21 graph invariants and 7 process signatures, while the operating rate estimators use 3 graph invariants and 3 process signatures.
}
\label{fig:decomposition}
\end{figure}

\subsection*{Contraction Under Anchoring}
\label{sub-sec:contraction}
\begin{figure}[H]
\centering
\includegraphics[width=\linewidth]{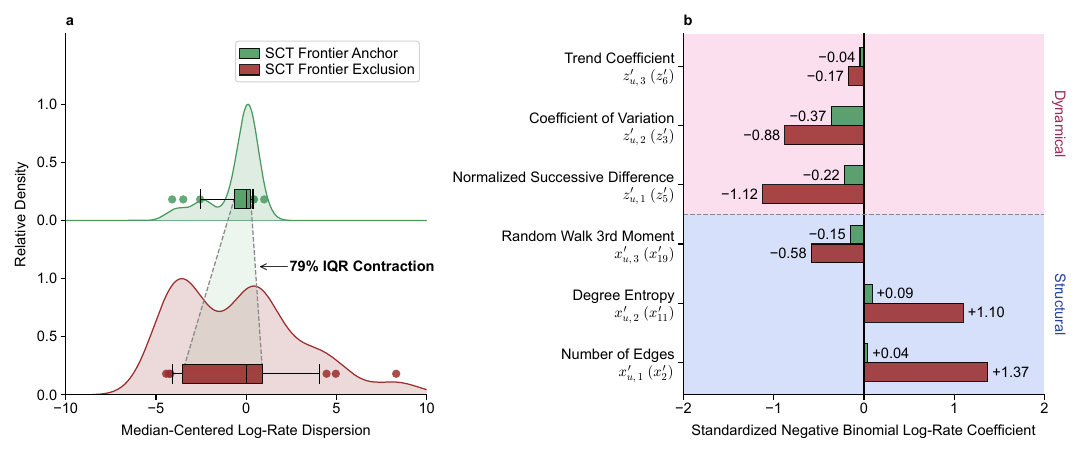}
\caption{
    Target dispersion and feature attribution. Out-of-sample Negative Binomial estimation under domain-level LOGO-CV across 25 systems. \textbf{a}. Median-centered dispersion of the observed log-rate $y$ targeted by unanchored estimation (SCT Frontier Exclusion, red, bottom) and the utilization slack $\tilde{y}$ targeted by SCT-FAR (SCT Frontier Anchor, green, top), where utilization slack is the out-of-sample SCT frontier estimate minus the EVT statistic and observed log-rate. Shaded curves exhibit Gaussian kernel densities (bandwidth factor 0.38) scaled independently to unit peak. Boxes exhibit medians and IQRs, whiskers span the 10th to 90th percentiles, and points exhibit systems beyond the whiskers. Dashed gray lines connect corresponding quartiles, and the annotation reports IQR contraction. \textbf{b}. Standardized log-rate coefficients for 3 process signatures (Dynamical, pink region) and 3 graph invariants (Structural, blue region) using SCT-FAR (green bars) and unanchored estimation (red bars). Coefficients are equally weighted outer-fold means and describe fitted associations. Parenthetical labels give the utilization feature numbers in \textit{SI Appendix}, Tables~\ref{tab:si-features}--\ref{tab:si-signatures}.
}
\label{fig:attribution}
\end{figure}

Frontier anchoring contracted the target prior to learning the utilization slack (Figs.~\ref{fig:decomposition} and~\ref{fig:attribution}a). Unanchored rate estimation targeted the observed log-rate $y = \ln(1 + \bar{r})$ (Eq.~\ref{eq:expected}), whereas frontier anchoring targeted the distance from the observed log-rate to the frontier after EVT calibration $\tilde{y} = \widehat{y}^* - e - y$ (Eq.~\ref{eq:slack}). The frontier-anchored rate estimates were out-of-sample and the target comparisons were common to all 3 GLM estimators. Under domain-level LOGO-CV, the Interquartile Range (IQR) of the target contracted 79\%, from 4.46 to 0.92 log units, and variance decreased 85\%, from 11.11 to 1.67. Across the 4 resampling regimes, the IQR contraction ranged from 75\% to 91\% and variance contraction from 82\% to 90\% (\textit{SI Appendix}, Table~\ref{tab:si-contraction}). The median utilization slack was 8.11 log units, ranging from 4.01 to 9.11 (\textit{SI Appendix}, Table~\ref{tab:si-estimates}). Although the capacity frontier lay far above typical activity, its distance from the expected operating rates varied much less than the rates themselves.
\enlargethispage{\baselineskip}

Anchoring to the frontier also reduced the influence of the number of edges (Fig.~\ref{fig:attribution}b). Under Negative Binomial domain-level LOGO-CV, the mean coefficient for the number of edges collapsed 97\%, from 1.37 to 0.04, and its mean absolute value fell 94\%, from 1.37 to 0.08 (\textit{SI Appendix}, Table~\ref{tab:si-coefficients}). Mean absolute coefficients decreased by 74\% to 94\% for the 3 graph invariants and by 58\% to 81\% for the 3 process signatures. They decreased in 71 of the 72 combinations of utilization features, GLM estimators, and resampling regimes. Under domain-level LOGO-CV, the coefficient of variation and normalized successive difference (both measures of temporal variability) retained the largest coefficients by magnitude in both overdispersed GLM estimators. Dispersion and coefficient changes were evaluated descriptively. Nevertheless, the frontier absorbed most of the influence from network size, and temporal variability dominated the remaining utilization features.

\subsection*{Decomposition Under Ablation}
\label{sub-sec:ablation}
A single shift of the capacity frontier outperformed unanchored rate estimation (Fig.~\ref{fig:ablation}a). The 4 component ablations removed the EVT statistic, replaced the 6 utilization features with a constant fitted on the training set, did both (frontier anchor only), or removed the frontier (\nameref{sec:ablation}). Under domain-level LOGO-CV, the shifted frontier resulted in 0.94 CI and 1.07 MAE, compared with 0.85 and 1.45 for unanchored estimation using all 6 features and Negative Binomial estimation (\textit{SI Appendix}, Table~\ref{tab:si-ablation}). Restoring the EVT statistic reduced MAE to 0.60 and placed 21/25 systems within a factor of 3. Restoring the utilization features reduced MAE to 0.39. With both components restored, CI was 0.98 and MAE was 0.32. 

Under domain-level LOGO-CV, Paired One-Sided Wilcoxon Signed-Rank Tests across 15 estimator-by-domain comparisons supported a decline in CI only after removal of the EVT statistic alone or the SCT frontier (Holm-adjusted $p < 0.001$ for both, $p = 0.738$ for utilization features exclusion, and $p = 0.330$ for the shifted frontier; \textit{SI Appendix}, Table~\ref{tab:si-superiority}). The tests supported higher MAE, RMSE, and GMME for all 4 component ablations (all Holm-adjusted $p < 0.001$). In all 12 combinations of GLM and resampling regime, the shifted frontier had lower MAE than unanchored estimation. SCT-FAR had the lowest MAE of the tested formulations (\textit{SI Appendix}, Tables~\ref{tab:si-ablation}--\ref{tab:si-ablation-complete}). Under $5$-Fold-CV, removing the EVT statistic increased MAE by less than 0.01 and reduced RMSE from 0.44 to 0.41 using a Negative Binomial estimator.  A common shift of each system's frontier therefore retained much of the agreement across disciplines, while EVT calibration and learned utilization reduced operating rate error.

\subsection*{Degradation Under Substitution}
\label{sub-sec:substitution}
Frontier-anchored estimation outperformed direct estimation using the same inputs (Fig.~\ref{fig:ablation}a). Feature match offset used the same 21 graph invariants and 7 process signatures to estimate the expected operating rate directly (\nameref{sec:ablation}). Both stages of the offset were fit at the median. The EVT statistic entered as a utilization feature, and the resulting estimates were uncapped. Under domain-level LOGO-CV, estimation-observation consensus was 0.98 using frontier-anchored estimation, 0.83 using feature match offset, and 0.85 under unanchored estimation  (\textit{SI Appendix}, Table~\ref{tab:si-ablation}). The corresponding MAE values were 0.32, 1.42, and 1.45, and GMME values were 1.47, 4.61, and 4.72, respectively. Frontier-anchored estimation had higher consensus and lower MAE, RMSE, and GMME than feature match offset in all 12 combinations of GLM and resampling regime (\textit{SI Appendix}, Table~\ref{tab:si-ablation-complete}). The comparison held the input measurements fixed while testing the complete frontier-anchored formulation. The advantage of frontier-anchored estimation over feature match offset therefore came from anchoring to the frontier and not just the information gain given by the inputs.

Prediction quality also depended on which frontier was assigned to each system (Fig.~\ref{fig:ablation}a). Arbitrary ceiling replaced the system-specific frontiers with a common constant above all training maxima. Under frontier remap, SCT-FAR was refit for 30 reassignments in which each system received another system's frontier. Under Negative Binomial domain-level LOGO-CV, consensus fell to 0.88 for arbitrary ceiling and 0.61 for frontier remap. MAE was 1.38 and 3.14, respectively, and GMME rose to 4.38 and 33.34. Reassigning the frontiers produced higher MAE than omitting them in 11 of the 12 combinations of GLM and resampling regime (\textit{SI Appendix}, Table~\ref{tab:si-ablation-complete}). The exception was Poisson domain-level LOGO-CV, where MAE was 3.03 with reassignment and 3.26 with the frontier omitted. Under domain-level LOGO-CV, paired superiority tests favored SCT-FAR over all 3 substitutions in all 4 metrics (all Holm-adjusted $p < 0.001$; \textit{SI Appendix}, Table~\ref{tab:si-superiority}). Using the systems' own frontiers resulted in higher consensus and lower error than either substitute across all 3 GLM estimators and 4 resampling regimes (\textit{SI Appendix}, Table~\ref{tab:si-ablation-complete}). Arbitrary ceiling and frontier remap therefore served as negative controls that indicated the estimates depended on each system's own frontier.

\subsection*{Persistence Under Temporal Separation}
\label{sub-sec:temporal}
\begin{figure}[H]
\centering
\includegraphics[width=\linewidth]{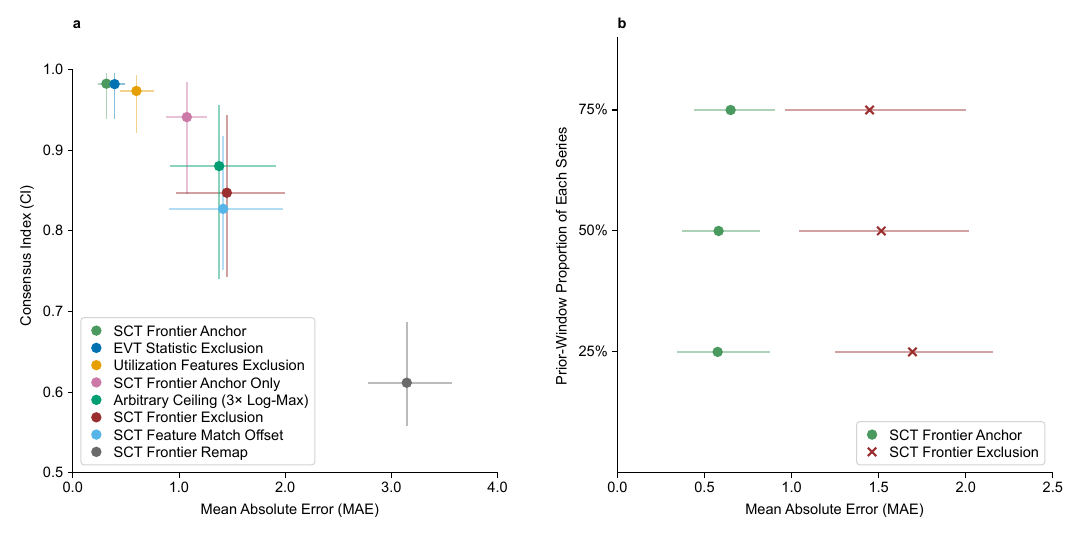}
\caption{
    Component ablation, substitution, and temporal separation. Out-of-sample Negative Binomial estimation under domain-level LOGO-CV across 25 systems. \textbf{a}. Mean Absolute Error (MAE) by Consensus Index (CI) for SCT-FAR (SCT Frontier Anchor) and 7 alternative formulations: removing the EVT statistic (EVT Statistic Exclusion), replacing utilization features with a fitted constant (Utilization Features Exclusion), removing both (SCT Frontier Anchor Only), substituting an arbitrary ceiling at 3 times the maximum training log-maximum within each outer and inner fold (Arbitrary Ceiling), removing the frontier (SCT Frontier Exclusion), estimating rates directly at the median from the same 28 SCT inputs with the EVT statistic as a coordinate and no cap (SCT Feature Match Offset), and reassigning frontier estimates across systems within each outer and inner fold over 30 reassignments (SCT Frontier Remap). \textbf{b}. MAE when process signatures, EVT statistics, and frontier training maxima are computed from the first 25\%, 50\%, or 75\% of each chronologically ordered series and expected operating rates from the remaining intervals, using SCT-FAR (green circles) and unanchored estimation (red crosses). Graph invariants span both windows. In \textbf{a} and \textbf{b}, markers exhibit point estimates and lines exhibit 95\% paired system-bootstrap percentile intervals with fitted estimators held fixed.
}
\label{fig:ablation}
\end{figure}

Frontier anchoring retained its advantage when process measurements preceded the target window (Fig.~\ref{fig:ablation}b; \textit{SI Appendix}, Table~\ref{tab:si-temporal}). Each rate series was divided chronologically at 25\%, 50\%, or 75\% of its intervals. The prior window supplied the process signatures, EVT statistic, and frontier training maxima, while the later window supplied the expected operating rate (\nameref{sec:temporal}). Graph invariants spanned both windows. At the 50\% division under domain-level LOGO-CV, anchoring increased Negative Binomial consensus from 0.81 to 0.95. MAE was 0.58 using SCT-FAR, compared with 0.32 in the full series and 1.51 under unanchored estimation in the divided series. Anchoring also reduced GMME from 5.00 to 1.89 and raised the number of systems within a factor of 3 from 11/25 to 21/25. At this division and resampling regime, paired bootstrap 95\% intervals excluded 0 for the differences in all 4 metrics in all 3 GLM estimators. After adjustment across the 12 division-by-regime comparisons, paired superiority tests at this setting supported frontier anchoring over unanchored estimation in MAE, RMSE, and GMME (all Holm-adjusted $p = 0.001$), but not in consensus (Holm-adjusted $p = 0.081$; \textit{SI Appendix}, Table~\ref{tab:si-temporal-tests}). SCT-FAR outperformed unanchored estimation in all 4 metrics across all 36 combinations of temporal division, GLM, and resampling regime. Across all 12 comparisons, superiority was supported for consensus in none and for MAE, RMSE, and GMME in all 12 (all Holm-adjusted $p \leq 0.002$; \textit{SI Appendix}, Table~\ref{tab:si-support}). Retraining SCT-FAR without the frontier cap changed 0/25 estimates in each of the 36 combinations (\textit{SI Appendix}, Table~\ref{tab:si-temporal}). The advantage over unanchored estimation therefore persisted when process inputs and target rates came from disjoint windows.

\pagebreak

Under domain-level LOGO-CV, frontier-anchored overdispersed estimators approached the accuracy of each system's prior mean. At the 50\% division, carrying that mean forward resulted in 0.96 CI, 0.47 MAE, 0.78 RMSE, and 1.69 GMME (\textit{SI Appendix}, Table~\ref{tab:si-temporal-tests}). Negative Binomial and Poisson-Tweedie MAE fell from 1.51 and 1.52 under unanchored estimation to 0.58 and 0.55 using SCT-FAR, respectively. SCT-FAR closed approximately 90\% and 93\% of the MAE difference between unanchored estimation and the prior mean for Negative Binomial and Poisson-Tweedie estimation, respectively. The estimators used each withheld system's prior process signatures and EVT statistic, while the reference used its prior mean rate directly. Carrying that mean forward resulted in the lowest error in this descriptive comparison. Nevertheless, frontier anchoring recovered most of the accuracy otherwise available from a system's own prior rate.

\section*{Discussion}
\label{sec:discussion}

Estimating operating rates with capacity frontier anchoring outperforms modeling them directly. SCT-FAR improved prediction quality relative to unanchored estimation while also outperforming a direct feature-matched estimator. The feature-matched estimator used the same graph invariant and process signature inputs, but treated the EVT statistic as a utilization feature and omitted the frontier. Estimating operating rates beneath the frontier was far more accurate than the direct estimate given identical inputs at inference time. The distance between capacity and typical activity is more uniform across heterogeneous networks than the typical activity itself.

The capacity frontier anchors operating rates across disciplinary boundaries. When domains were withheld from training, frontier-anchored overdispersed estimators placed all 25 systems within a factor of 3 of observed operating rates that spanned nearly 6 orders of magnitude (${\sim}$730,000$\times$). Prediction quality under domain-level LOGO-CV was equivalent to discipline-level LOGO-CV and repeated $k$-Fold-CV within the empirically derived margins. Relationships learned in unrelated domains were useful despite wide differences in substance, scale, and dynamics. Operating rate estimation can therefore use empirical evidence beyond a system's own substantive boundary without a domain-specific model of the underlying dynamics.

Operating rates are tethered to the capacity frontier. Although the frontier lay far above the observed operating rates, it absorbed the majority of the target variability before utilization was learned, which indicates that the frontier does not need to be tight to be informative. Even without the utilization features or the EVT statistic, shifting each system's frontier by a shared constant outperformed unanchored estimation. By contrast, reassigning frontiers across systems was broadly less accurate than omitting the frontier altogether, even after retraining. The frontier sets the scale of typical activity, while EVT calibration and learned utilization absorb the remaining slack.

Capacity frontier anchoring is informative across time. SCT-FAR consistently outperformed unanchored estimation when prior process measurements were used to predict later operating rates across all 3 temporal divisions, all 3 GLM estimators, and all 4 resampling regimes. SCT-FAR is not yet a forecasting technique. However, estimates learned from other domains approached the accuracy of carrying each system's prior operating rate forward. The frontier captures much of the scale otherwise supplied by a system's own history. All findings are conditioned on the 25 tested systems, their representations, the slack decomposition, and the daily temporal aggregation. Broader corpora, different system representations, more diverse estimators, different time horizons, and alternative temporal scales all provide direct tests of SCT-FAR.

\section*{Materials and Methods}
\label{sec:methods}

\subsection*{N3S Definition}
Within SCT, an N3S contains a fixed network substrate $G$, an observable dynamical process $S$, and a measurable maximum rate $r_{\max}$ \citep{ref122}. The network substrate contains finite elements with relational or attribution structure. The dynamical process is a time-indexed sequence of observed events or reconstructed events from published schedules. Each event is attributable or relates to one or more elements of the network substrate. A given measurement convention converts the sequence into a rate series. Membership requires records for all 3 components. Operational recastings were fixed across all reported evaluations. Systems without an identifiable substrate or with only aggregate observations lacking substrate attribution were excluded from analyses (\textit{SI Appendix}, Table~\ref{tab:si-corpus}). Any rate series with a measurable maximum rate also has a measurable expected operating rate across the same observation window. Membership and operational recastings are identical to the companion study.

\subsection*{Data and Corpus Composition}
The corpus contained 25 systems across 5 broad domains: Earth \& Physical Sciences, Life Sciences \& Medicine, Technology \& Information, Trade \& Institutions, and Transportation \& Infrastructure. Each of the 5 broad domains contained 5 individual disciplines (\textit{SI Appendix}, Table~\ref{tab:si-corpus} and \hyperref[sec:si-note-processing]{Note~S1}). Network substrates ranged from 5 to 10,356,390 nodes and from 10 to 7,220,486,175 edges. Maximum rates ranged from 3 to 1,323,743 observations per day. Observation windows ranged from 30 to 8,014 days. Rate series contained 18 to 6,296 intervals and 39 to 474,884,565 total observations. Expected operating rates ranged from 0.89 to 649,636.89 observations per day (\textit{SI Appendix}, Table~\ref{tab:si-rates}). The ratio of expected to maximum rate ranged from 6.31\% to 83.45\%. Measurements shared no units prior to encoding. Each system contributed exactly one record containing its graph invariants $x$, process signatures $z$, series length $L$, total count $M$, and maximum rate $r_{\max}$.

\subsection*{Network Substrate Construction}
Network substrates were represented as static, unweighted, and undirected graphs. They were strictly held fixed across their observation windows. Nodes represented units. Edges represented native connections between nodes or constructed associations. Directed and weighted edges were converted to undirected and unweighted edges. Multi-edges and self-loops were removed. Isolated nodes were retained. Each network substrate is formally defined as a simple graph $G$:
\begin{equation}
    G \;=\; (V, E),
    \qquad
    E \subseteq \binom{V}{2}
\label{eq:graph}
\end{equation}
Let $\mathcal{O}$ denote the observations from which the dynamical process $S$ was constructed. An attribution map assigned each observation $o \in \mathcal{O}$ a nonempty set $a(o) \subseteq V \cup E$, where $V$ and $E$ denote the node and edge sets, respectively. Interaction logs formed unions of observed pairs or complete bipartite graphs over documented entity types. There were 4 network substrates (\textbf{\textit{college}}, \textbf{\textit{email}}, \textbf{\textit{mooc}}, \textbf{\textit{overflow}}) defined as complete bipartite graphs $K_{m,n}$ by sizes $m$ and $n$. Each $G$ served as the fixed network substrate to which observations of the system's dynamical process were attributed.

\subsection*{Dynamical Process Construction}
Dynamical processes were constructed from empirical observations. For continuous records, measurements were discretized using system-specific thresholds (\textit{SI Appendix}, Table~\ref{tab:si-corpus}). Event counts were aggregated into uniform daily intervals using UTC timestamps or consecutive 24-hour periods. Note the exception of 1 system (\textbf{\textit{celegans}}) where developmental transitions were reconstructed from published timings using a 30-day dauer duration. Each dynamical process is formally defined as a chronologically ordered discrete daily rate series $S$:
\begin{equation}
    S \;=\; \left\{ r_{t} \right\}_{t \in T},
    \qquad
    r_{t} \;=\; \frac{n_{t}}{\Delta t},
    \qquad
    \Delta t \;=\; 1\ \mathrm{day}\ (24\ \mathrm{hours})
    \label{eq:series}
\end{equation}
where $n_{t}$ is the event count in interval $t$ and $T$ is the chronologically ordered set of intervals. The number of included intervals is $L = \lvert T \rvert$, with series mean $\bar{r} = L^{-1}\sum_{t \in T} r_t$. Source conventions determined interval inclusion. For 19 systems, $T$ contained only days with at least one recorded event. There were 5 systems (\textbf{\textit{metrla}}, \textbf{\textit{pemsbay}}, \textbf{\textit{montevideo}}, \textbf{\textit{windmill}}, and \textbf{\textit{wiki}}) that supplied regular snapshots aggregated into consecutive daily intervals, including zero-event days, and 1 system (\textbf{\textit{chickenpox}}) that computed a daily-average rate at each weekly report date. Each $S$ served as the realization of the system's dynamical process across its observation window.

\subsection*{Maximum and Expected Rate Targets}
The frontier target for each system was the log-transformed maximum rate realized across its observation window, as in the companion study. The estimation target was the log-transformed expected operating rate across the same window. The log-transformation compresses the range of rates. For each rate series $S$ on interval set $T$ (Eq.~\ref{eq:series}), the maximum rate $r_{\max}$ and log-transformed maximum rate target $y^*$ are formally defined as:
\begin{equation}
    y^{*} \;=\; \ln\!\left(1 + r_{\max}\right),
    \qquad
    r_{\max} \;=\; \max_{t \in T} r_t
\label{eq:maximum}
\end{equation}
The expected operating rate $\bar{r}$ and log-transformed expected rate target $y$ are formally defined as:
\begin{equation}
    y \;=\; \ln\!\left(1 + \bar{r}\right),
    \qquad
    \bar{r} \;=\; \frac{M}{L} \;=\; \frac{1}{L}\sum_{t \in T} r_t
\label{eq:expected}
\end{equation}
where the total count $M$ and the number of included intervals $L$ are:
\begin{equation}
    M \;=\; \sum_{t \in T} n_t,
    \qquad
    L \;=\; \lvert T \rvert
\label{eq:totals}
\end{equation}
Maxima can grow with observation window length \citep{ref58,ref59,ref60}. Observation windows varied across sources and were held at their recorded durations. Expected rates were averages across the observation window and conditioned on interval inclusion. For the 19 systems whose intervals contained only days with recorded events, $\bar{r}$ was the expected rate of an active day. All targets remained conditional on their recorded observation windows (\textit{SI Appendix}, Table~\ref{tab:si-corpus}). Each $y^*$ served as the observed target bounded by the capacity frontier and each $y$ as the observed target that SCT-FAR estimated.

\subsection*{Encoding and Standardization}
\label{sec:encoding}
Each network substrate was encoded using 21 graph invariants across 5 categories: simple, cohesion, extremal, statistical, and spectral. The mapping $G \to x$ is formally defined as:
\begin{equation}
    x \;=\; \phi(G) \;=\; (x_1, x_2, \ldots, x_{21}) \;\in\; \mathbb{R}^{21}
\label{eq:invariants}
\end{equation}
For the 4 complete bipartite substrates (\textbf{\textit{college}}, \textbf{\textit{email}}, \textbf{\textit{mooc}}, \textbf{\textit{overflow}}), invariants were evaluated using exact analytical expressions for $K_{m,n}$ to avoid instantiating billions of edges.

Each dynamical process was encoded using 7 process signatures across 5 categories: dependence, dispersion, volatility, trend, and asymmetry. The mapping $S \to z$ is formally defined as:
\begin{equation}
    z \;=\; \psi(S) \;=\; (z_1, z_2, \ldots, z_7) \;\in\; \mathbb{R}^{7}
\label{eq:signatures}
\end{equation}
The utilization vector contained 6 features drawn from $x$ and $z$. The mapping $(x, z) \to u$ is formally defined as:
\begin{equation}
    u \;=\; (x_{u,1}, x_{u,2}, x_{u,3}, z_{u,1}, z_{u,2}, z_{u,3}) \;\in\; \mathbb{R}^{6}
\label{eq:utilization}
\end{equation}
where $x_{u,1} = x_2$, $x_{u,2} = x_{11}$, $x_{u,3} = x_{19}$ are the number of edges, degree entropy, and random walk 3rd moment, and $z_{u,1} = z_5$, $z_{u,2} = z_3$, $z_{u,3} = z_6$ are the normalized successive difference, coefficient of variation, and trend coefficient, respectively (\textit{SI Appendix}, Tables~\ref{tab:si-features}--\ref{tab:si-signatures}). 

Utilization features were specified \textit{a priori} from 3 graph invariant categories (simple, statistical, and spectral) and 3 process signature categories (volatility, dispersion, and trend), excluding count-scaled signatures. Fano factor was excluded, such that no utilization feature could retain count-scale. All utilization features were fixed across all reported evaluations. 

Each coordinate $v$ of $x$, $z$, and $u$ was replaced by its signed logarithm $\operatorname{sgn}(v)\ln(1 + \lvert v \rvert)$, centered by in-sample means, and scaled by in-sample population standard deviations, with 0 standard deviations replaced by 1. The standardized vectors after transformation are formally defined as:
\begin{equation}
    x' \;=\; \frac{x - \mu_x}{\sigma_x},
    \qquad
    z' \;=\; \frac{z - \mu_z}{\sigma_z},
    \qquad
    u' \;=\; \frac{u - \mu_u}{\sigma_u}
\label{eq:standardize}
\end{equation}
Means and scales were fit strictly in-sample. Unlike the ordinary logarithm, the signed logarithm is defined at 0 and for the negative values of correlation, skewness, and kurtosis coordinates, preserving their signs while compressing coordinates that span orders of magnitude, such as the number of edges. Because $u$ shared the transformation and training set of $x$ and $z$, $u'$ was the corresponding subvector of $x'$ and $z'$.

All features met the admission criteria: classical, deterministic, global to the network or series, free of arbitrary thresholds, without external parameters, and finite.

\subsection*{Frontier Learning}
\phantomsection
\label{sec:frontier}
The capacity frontier was learned through the two-stage log-additive formulation of SCT \citep{ref122}. The structural stage (stage 1) was $f_C(x')$, and the process stage (stage 2) was $f_R(z')$. The same estimator type was trained separately in each stage. Hyperparameters were held constant. The estimated frontier value $\widehat{y}^*$ is formally defined as:
\begin{equation}
\widehat{y}^* = F(x', z') = f_C(x'; \tau_C) + f_R(z'; \tau_R)
\label{eq:frontier}
\end{equation}
where log-transformed maximum rates are bounded by this envelope ($y^* \leq \widehat{y}^*$), subject to slack and potential violations. Both stages used linear quantile regression \citep{ref22}, 1 of the 9 frontier estimators evaluated in the companion study. Unlike the companion study, the frontier inputs $x$ and $z$ were signed log-transformed before standardization (Eq.~\ref{eq:standardize}).
\pagebreak

Stage 1 trained the structural component $f_C(x'; \tau_C)$ to target $y^{*}$ at $\tau_C = 0.99$. It placed the learned function near the upper envelope given the graph invariants \citep{ref29}. Stage 2 trained the process component $f_R(z'; \tau_R)$ to the signed residual $y^{*} - f_C(x'; \tau_C)$ at $\tau_R = 0.50$. Subtracting the process stage's training mean $\mu_R$ fixed its additive offset \citep{ref67}, resulting in the centered contribution $f_R(z'; \tau_R)$ while leaving $f_C(x'; \tau_C)$ unchanged. Summing both stages resulted in the frontier estimate $\widehat{y}^*$.

Each stage minimized mean pinball loss with $\ell_1$-penalized slopes (penalty 0.1), an unpenalized intercept, and the \texttt{HiGHS 1.8.0} solver. The estimator is deterministic given its training set. Frontier values for withheld and inner validation systems were estimated out-of-sample, such that a system's own maximum rate never trained the frontier beneath which its operating rate was estimated. Systems within each training set received in-sample frontier estimates as offsets.

\subsection*{Extreme Value Calibration}
\phantomsection
\label{sec:evt}
The EVT statistic approximates the log-separation between the maximum and the mean of a rate series. For $L$ independent Gaussian observations with mean $\bar{r}$ and standard deviation $s$, the expected maximum grows to leading order as $\bar{r} + s\sqrt{2 \ln L}$ \citep{ref58,ref179,ref181}. The ratio of the maximum to the mean is then approximately $1 + c\sqrt{2 \ln L}$, where $c = s/\bar{r}$ is the coefficient of variation. The EVT statistic $e$ is formally defined as:
\begin{equation}
    e \;=\; \ln\!\left(1 + c\,\sqrt{2 \ln L}\right)
\label{eq:evt}
\end{equation}
where $L$ was floored at 2. Subtracting $e$ from the frontier estimate adjusts a reference for the maximum rate toward a reference for the expected rate. The statistic uses only the coefficient of variation and the series length. It carries no claim that observations are independent or Gaussian \citep{ref180,ref123}. Departures from this approximation were left to the learned utilization.

\subsection*{Learned Utilization}
\phantomsection
\label{sec:utilization}
The learned utilization modeled the remaining log-separation beneath the calibrated frontier from the standardized utilization features $u'$ (Eq.~\ref{eq:standardize}). The learned utilization $g(u')$ is formally defined as:
\begin{equation}
    g(u') \;=\; \beta_0 + \beta^{\top} u'
\label{eq:learned-utilization}
\end{equation}
where $\beta_0 \in \mathbb{R}$ is the intercept and $\beta \in \mathbb{R}^{6}$ is the coefficient vector. The learned utilization was trained by 3 GLM estimators with logarithmic links \citep{ref138,ref177}. Given a fixed offset $o$, let $\mu = \exp(o + g(u'))$ denote the mean implied by the linear predictor. 

Poisson estimation modeled the total count $M$ with mean $L\mu$ and variance equal to its mean, such that the series length entered as exposure. Negative Binomial estimation modeled the expected rate $\bar{r}$ with mean $\mu$ and variance $\mu + \alpha\mu^{2}$ \citep{ref140,ref182,ref178}. Poisson-Tweedie estimation modeled $\bar{r}$ with mean $\mu$ and variance $\mu + \phi\mu^{p}$ at fixed power $p = 1.75$ \citep{ref142,ref141}, trained by extended quasi-likelihood \citep{ref143,ref144}. The 2 overdispersed GLM estimators evaluated their likelihoods at non-integer expected rates. Dispersion parameters $\alpha$ and $\phi$ were estimated within each training set by alternating with the coefficients for 3 iterations.

Coefficients minimized the scaled negative log-likelihood or deviance with an $\ell_2$ penalty $(\lambda/2n)\lVert\beta\rVert_2^2$ \citep{ref139}, where $n$ is the training sample size and the intercept was unpenalized. Optimization used L-BFGS-B with analytical gradients \citep{ref145}. The penalty was selected from $\lambda \in \{1, 2, 5, 10\}$ by inner $4$-Fold-CV as the value minimizing the mean absolute difference between $\ln \bar{r}$ and $\ln \widehat{r}$ (Eq.~\ref{eq:far}) across inner validation systems. The estimator was then refit on the full training set. Likelihood scaling, initialization, and numerical bounds are specified in the supplement (\textit{SI Appendix}, \hyperref[sec:si-note-estimation]{Note~S2}).

\subsection*{Frontier Anchored Rates}
\phantomsection
\label{sec:far}
SCT-FAR combined the frontier estimate $\widehat{y}^*$ (Eq.~\ref{eq:frontier}), the EVT statistic $e$ (Eq.~\ref{eq:evt}), and the learned utilization $g(u')$ (Eq.~\ref{eq:learned-utilization}) to estimate the expected operating rate as a log-additive distance beneath the calibrated frontier. The estimated rate $\widehat{r}$ is formally defined as:
\begin{equation}
    \ln \widehat{r} \;=\; \min\!\left\{\, \widehat{y}^* - e + g(u'),\;\; \widehat{y}^* \,\right\}
\label{eq:far}
\end{equation}
where the calibrated frontier $o = \widehat{y}^* - e$ entered as a fixed offset with unit coefficient \citep{ref138,ref177} and estimates were capped at the frontier estimate. Unanchored estimation set $o = 0$ and removed the cap, such that $\ln \widehat{r} = g(u')$. Estimated log-rates are $\widehat{y} = \ln(1 + \widehat{r})$. The distance left for the learned utilization to explain is the utilization slack $\tilde{y}$, formally defined as:
\begin{equation}
    \tilde{y} \;=\; \widehat{y}^* - e - y
\label{eq:slack}
\end{equation}
The dispersion of $\tilde{y}$ across systems was compared with that of $y$ prior to training the learned utilization (\nameref{sec:inference}).

\subsection*{Performance Metrics}
\phantomsection
\label{sec:performance-metrics}
Estimation-observation consensus was measured using the Consensus Index (CI). CI is the geometric mean of rescaled Spearman rank correlation $\rho_s^{+} = (1 + \rho_s)/2$ \citep{ref42}, top-weighted Rank-Biased Overlap (RBO) \citep{ref43}, and distance correlation ($\mathrm{dCor}$) \citep{ref44}, formally defined as:
\begin{equation}
\mathrm{CI} \;=\;
\Big[
\rho_s^{+} \cdot \mathrm{RBO} \cdot \mathrm{dCor}
\Big]^{1/3} \in [0, 1]
\label{eq:ci}
\end{equation}
$\rho_s$ used average ranks for ties and was set to 0 when either vector was constant, resulting in $\rho_s^{+} = 0.5$. RBO evaluated descending rankings with persistence $p_{\mathrm{RBO}} = 0.9$. Ties were resolved by ascending input index. RBO used tail extrapolation from agreement at the last evaluated depth. $\mathrm{dCor}$ used the biased V-statistic sample estimator with Euclidean-distance exponent 1 and 0 for a constant vector. 

All CI components were clipped to $[0, 1]$ against floating-point imprecision. CI measured estimation-observation consensus between estimated log-rates $\widehat{y}$ and observed log-rates $y$. Note that CI = 1 under perfect consensus, which requires that all 3 components be in perfect agreement ($\rho_s^{+} = \mathrm{RBO} = \mathrm{dCor} = 1$).

Prediction error was measured using the Mean Absolute Error (MAE), Root Mean Squared Error (RMSE), and Geometric Mean Multiplicative Error (GMME) across $n$ evaluated systems. MAE is the mean absolute difference between observed log-rates $y_i$ and estimated log-rates $\widehat{y}_i$, formally defined as:
\begin{equation}
    \mathrm{MAE} \;=\; \frac{1}{n}\sum_{i=1}^{n} \lvert y_i - \widehat{y}_i \rvert
\label{eq:mae}
\end{equation}
RMSE is the square root of the mean squared difference between observed log-rates $y_i$ and estimated log-rates $\widehat{y}_i$, formally defined as:
\begin{equation}
    \mathrm{RMSE} \;=\; \Big[\frac{1}{n}\sum_{i=1}^{n} {(y_i - \widehat{y}_i)}^{2}\Big]^{1/2}
\label{eq:rmse}
\end{equation}
GMME is the geometric mean of the multiplicative error between estimated rates $\widehat{r}_i$ and observed rates $\bar{r}_i$ \citep{ref149}, formally defined as:
\begin{equation}
    \mathrm{GMME} \;=\; \exp\!\Big[\frac{1}{n}\sum_{i=1}^{n} \Big\lvert \ln\frac{\widehat{r}_i}{\bar{r}_i} \Big\rvert\Big] \in [1, \infty)
\label{eq:gmme}
\end{equation}
The multiplicative error of a system is $\max(\widehat{r}_i/\bar{r}_i,\, \bar{r}_i/\widehat{r}_i)$. The number of systems within a factor of 2 or 3 counts multiplicative errors of at most 2 or 3, respectively. For numerical stability, rates were floored at $10^{-10}$ within the ratio. MAE and RMSE are expressed in natural-log units. Note that GMME = 1 under perfect agreement.

Consensus and error serve as paired metrics designed to measure complementary aspects of prediction quality. CI measures system-specific fidelity by capturing monotonic ordering, high-rate overlap, and statistical dependence, independently of scale. MAE, RMSE, and GMME measure the distance between estimated and observed rates on the logarithmic and original scales. Critically, neither is sufficient in isolation. A constant shift applied to every estimate preserves consensus while degrading error. Conversely, estimates that are accurate on average can still misorder systems. A valid estimate of expected operating rates must simultaneously demonstrate fidelity and accuracy.

\subsection*{Resampling and Leakage Control}
\phantomsection
\label{sec:resampling}
Generalization was evaluated using 4 resampling regimes: domain-level LOGO-CV, discipline-level LOGO-CV, and repeated $5$-Fold-CV and $10$-Fold-CV \citep{ref146}. Domain-level LOGO-CV withheld 1 of the 5 broad domains for each domain. Discipline-level LOGO-CV withheld 1 of the 25 disciplines for each discipline \citep{ref68,ref69,ref70,ref74,ref107,ref172}. LOGO-CV folds were deterministic. $k$-Fold-CV used random reshuffling with seed 42 for reported estimates and 30 repetitions for resampling equivalence \citep{ref73}. Repetitions were drawn across seeds $42 + b$ for $b = 0, \ldots, 29$. Penalty selection was nested within each training set \citep{ref147}, using inner $4$-Fold-CV with random reshuffling and seed 42.

Within each outer and inner fold, the standardizers for $x$, $z$, and $u$ (Eq.~\ref{eq:standardize}), both estimators $f_C(\cdot)$ and $f_R(\cdot)$, the process centering mean $\mu_R$ (Eq.~\ref{eq:frontier}), the dispersion parameters, and the coefficients of the learned utilization (Eq.~\ref{eq:learned-utilization}) were fit \textit{exclusively} on the training set. Estimators were freshly cloned on every fold. Frontier estimates for inner validation systems were produced by frontiers trained on the inner training systems. At inference time, a withheld system supplied its graph invariants $x$, process signatures $z$, and series length $L$. Its expected rate $\bar{r}$, total count $M$, and maximum rate $r_{\max}$ did not enter standardization, frontier estimation, penalty selection, or coefficient estimation. Recall that $y$ and $y^*$ were log-transformed, which does not require parameter fitting. Information from out-of-sample targets did not enter model training during cross-validation.

Process signatures of a withheld system were computed from the same rate series as its expected rate. The frontier's process stage received all 7 process signatures. The EVT statistic and learned utilization received only utilization features without count-scale. Feature match offset (\nameref{sec:ablation}) and temporal separation (\nameref{sec:temporal}) evaluated this dependence.

\subsection*{Component Ablation and Substitution}
\phantomsection
\label{sec:ablation}
There were 7 alternative formulations compared with SCT-FAR using the original training folds, nested penalty selection, and standard estimator protocols (\textit{SI Appendix}, Table~\ref{tab:si-protocol}). The 4 component ablations removed elements of SCT-FAR (Eq.~\ref{eq:far}). EVT statistic exclusion used the uncalibrated offset $\widehat{y}^*$, such that $\ln \widehat{r} = \min\{\widehat{y}^* + g(u'), \widehat{y}^*\}$. Utilization features exclusion replaced the learned utilization with its intercept, such that $\ln \widehat{r} = \min\{\widehat{y}^* - e + \beta_0, \widehat{y}^*\}$. Frontier anchor only removed both, such that $\ln \widehat{r} = \min\{\widehat{y}^* + \beta_0, \widehat{y}^*\}$. Frontier exclusion was unanchored estimation, such that $\ln \widehat{r} = g(u')$.

The 3 substitutions replaced components of SCT-FAR while retaining its remaining structure. Arbitrary ceiling replaced $\widehat{y}^*$ in the offset and the cap with the constant $3\max_{j} y_j^{*}$ across training systems $j$, computed separately within each outer and inner training set. Feature match offset replaced the frontier estimate with a direct estimate of the expected rate. The two-stage formulation (Eq.~\ref{eq:frontier}) was trained on the same $x'$ and $z'$ to target $y$ at $\tau_C = \tau_R = 0.50$, and its estimates replaced the frontier offset under the same fold protocol. The EVT statistic was not subtracted. It was appended to $u$ as a 7th coordinate, and estimates were not capped. This formulation received the same 28 inputs as SCT-FAR without an upper envelope. Frontier remap reassigned frontier estimates within each outer and inner fold, such that system $i$ received $\widehat{y}_{\pi(i)}^{*}$ with $\pi(i) \ne i$ from the frontier trained on that fold's training systems. Training systems exchanged estimates by a uniform derangement, and each withheld or inner validation system received the estimate of another system in its fold, drawn uniformly. Each system retained its own $e$ and $u'$. SCT-FAR was refit under 30 independent reassignments, and metrics were averaged across reassignments after scoring.

\subsection*{Temporal Separation}
\phantomsection
\label{sec:temporal}
Temporal separation split each chronologically ordered rate series at proportion $\zeta \in \{0.25, 0.50, 0.75\}$. The prior window contained the first $L_A = \lfloor \zeta L \rfloor$ intervals and the later window the remaining $L_B = L - L_A$ intervals, with at least 3 intervals in each. The prior window supplied the process signatures $z$, the coefficient of variation and series length $L_A$ of the EVT statistic (Eq.~\ref{eq:evt}), and the frontier training target $y_A^{*}$, the log-transformed maximum rate of the prior window (Eq.~\ref{eq:maximum}). The later window supplied the estimation target $y_B = \ln(1 + \bar{r}_B)$, the log-transformed expected rate of the later window (Eq.~\ref{eq:expected}). Graph invariants were static and spanned both windows.

SCT-FAR and unanchored estimation were refit for each division under all 4 resampling regimes and all 3 GLM estimators. The 50\% division under domain-level LOGO-CV was the primary setting. A carry-forward reference estimated the later rate from the prior rate as $\widehat{y}_B = \ln(1 + \bar{r}_A)$ without training \citep{ref148}. SCT-FAR was also refit without the cap (Eq.~\ref{eq:far}), including penalty selection.

\subsection*{Evaluation and Statistical Inference}
\phantomsection
\label{sec:inference}
Inference used 15 estimator-by-domain comparisons. Within each of the 5 broad domains, CI, MAE, RMSE, and GMME were computed from the out-of-sample estimates for each of the 3 GLM estimators. Metrics under repeated $k$-Fold-CV and frontier remap were averaged across their 30 repetitions after scoring. Point estimates in the main results are reported for Negative Binomial estimation unless stated otherwise. All 3 GLM estimators are reported in the supplement.

Paired differences were summarized by their median. All comparisons used One-Sided Wilcoxon Signed-Rank Tests \citep{ref45}, assuming symmetric paired-difference distributions with location parameter $\theta$. Inference was conditional on the given panel whose shared systems, GLM estimators, and cross-validation folds induced dependence that may affect $p$-value calibration.

For a margin $\delta > 0$, resampling equivalence used TOST~\citep{ref47} of $H_{01}: \theta \le -\delta$ and $H_{02}: \theta \ge \delta$, with paired differences computed as comparison regime minus domain-level LOGO-CV. Equivalence required rejection of both nulls with the TOST $p$-value taken as the larger of the 2 one-sided values \citep{ref78}. Margins were empirically derived as the IQR across the 3 GLM-level means under domain-level LOGO-CV, rounded up to 2 decimal places to keep every margin positive ($\delta_{\mathrm{CI}} = 0.01$, $\delta_{\mathrm{MAE}} = 0.25$, $\delta_{\mathrm{RMSE}} = 0.26$, and $\delta_{\mathrm{GMME}} = 0.57$). Margins therefore reflected the dispersion between GLM estimators.

Component ablation, substitution, and temporal separation tested superiority of SCT-FAR over each alternative. Paired differences were such that positive values favored SCT-FAR. That is, they were SCT-FAR minus alternative for CI and alternative minus SCT-FAR for MAE, RMSE, and GMME. Each test assessed $H_0: \theta \le 0$ versus $H_1: \theta > 0$. Superiority required rejection of the null and a positive median paired difference.
\pagebreak

Holm-Bonferroni adjustments (Holm-adjusted $p$, denoted $p_{\mathrm H}$) \citep{ref46} used a significance threshold of 0.05 separately for each metric within 4 comparison sets: 3 resampling regimes, 7 alternative formulations under domain-level LOGO-CV, all 28 combinations of alternative formulation and resampling regime, and all 12 combinations of temporal division and resampling regime. The primary temporal setting was adjusted within the 12 temporal comparisons.

Rank-biserial effect sizes were computed as $r = (W_{+} - W_{-})/(W_{+} + W_{-})$ from nonzero paired differences \citep{ref71}. Here $W_{+}$ and $W_{-}$ are the sums of ranks of absolute differences with positive and negative signs, respectively, with average ranks for ties.

Paired bootstrap intervals resampled the 25 systems with replacement across 10,000 realizations \citep{ref75,ref176}. Estimates were held fixed, and the same resampled systems were shared across all formulations, resampling regimes, and temporal divisions. Percentile 95\% intervals were computed for each metric and for the paired difference between each alternative and SCT-FAR. Intervals for CI used the first 1,000 realizations. Bootstrap intervals describe variation across systems conditional on the trained estimators and do not include training variability.

Target dispersion and standardized coefficients were descriptive (Fig.~\ref{fig:attribution}). Dispersion was measured using the IQR and the population variance across the 25 systems, where contraction is 1 minus the ratio of the dispersion of $\tilde{y}$ to that of $y$. Coefficients were equally weighted means across outer folds, and their reduction is 1 minus the ratio of mean absolute coefficients using SCT-FAR to those under unanchored estimation. Differences, ratios, and percentages were computed before rounding.

\subsection*{Implementation and Reproducibility}
\label{sub-sec:imp-rep}

All analyses were implemented in \texttt{Python 3.11.9} \citep{ref86,ref102}. All dependency versions are pinned in the repository's \texttt{requirements.txt}. Graphs, processes, and encodings used \texttt{python-igraph 1.0.0} \citep{ref48,ref93}, \texttt{NumPy 2.3.5} \citep{ref81,ref96}, \texttt{SciPy 1.16.3} \citep{ref82,ref97}, and \texttt{pandas 3.0.0} \citep{ref83,ref84}. Urban street network construction used \texttt{NetworkX 3.5} \citep{ref91,ref98} and \texttt{OSMnx 2.0.6} \citep{ref118,ref119}.

Public dataset retrieval was conducted using \texttt{requests 2.32.5} \citep{ref120}. Temporal graph datasets were loaded using \texttt{torch-geometric 2.7.0} \citep{ref89,ref99} and \texttt{torch-geometric-temporal 0.56.2} \citep{ref90,ref100}. Observational records for gravitational wave and meteorological systems were retrieved using \texttt{gwosc 0.8.1} and \texttt{meteostat 1.7.6}, respectively \citep{ref116,ref117}.

Estimators used \texttt{scikit-learn 1.8.0} \citep{ref72,ref94} and \texttt{SciPy 1.16.3} \citep{ref82,ref97}. Distance correlation was computed using \texttt{dcor 0.7} \citep{ref88}, and scientific figures were generated with \texttt{matplotlib 3.9.2} \citep{ref92,ref101}. Unspecified settings followed library defaults.

All stochastic procedures started from random seed 42 with repeat indices applied as fixed numerical offsets. Cross-validation folds, frontier reassignments, and bootstrap realizations originated from seeded generators. 

All estimators are deterministic given their training sets and seeds. Results reproduced with the code repository, corpus, and environment specifications are subject to floating-point imprecision.
\pagebreak

\section*{Data, Materials, and Software Availability}
\label{sec:data-code}
The corpus was collated from publicly available data sources (\textit{SI Appendix}, Table~\ref{tab:si-corpus}). The records are archived at: \url{https://doi.org/10.6084/m9.figshare.35235892}. 

The scripts and notebooks that reproduce every result, figure, and table are distributed with the source code repository at: \url{https://github.com/nickkunz/network-capacity}.

\section*{Acknowledgments}
\label{sec:acknowledge}
We would like to thank F. Parise, W. Xu, S. Visvesvaran, and N. de Santi for their early feedback and encouragement. This work was supported by Cornell Systems Engineering and Gao Labs.

\section*{Author Contributions}
\label{sec:authors}
N. Kunz initiated and developed the concept, methods, implementation, testing, documentation, and manuscript. H. O. Gao initiated and supervised the development of the investigation and manuscript.

\section*{Competing Interest Statement}
\label{sec:competing}
The authors declare no competing interest.

\newpage
\bibliographystyle{ref}
\setlength{\bibsep}{7.5pt plus 4pt minus 2pt}
\bibliography{ref}
\label{MainLastPage}

\clearpage
\setcounter{page}{1}
\renewcommand{\thepage}{S\arabic{page}}
\fancyfoot[C]{Pg. \thepage \space of \pageref*{LastPage}}
\begingroup
\renewcommand{\tablename}{Table}
\renewcommand{\thetable}{S\arabic{table}}
\renewcommand{\theHtable}{supp.\arabic{table}}
\setcounter{table}{0}
\captionsetup[table]{font=footnotesize,labelfont=bf,labelsep=period,justification=raggedright,singlelinecheck=false}
\setlength{\tabcolsep}{3pt}
\renewcommand{\arraystretch}{1.15}
\footnotesize

\section*{SI Appendix}
\begingroup
\captionsetup{hypcap=false}
\captionof{table}{Corpus composition, definitions, sources, and date provenance.}
\label{tab:si-corpus}
\endgroup

\begin{center}
\rotatebox{90}{%
\begin{minipage}{.92\textheight}
\scriptsize
\setlength{\tabcolsep}{2pt}
\begin{tabular}{@{}
    >{\raggedright\arraybackslash}p{\dimexpr.08\linewidth-2\tabcolsep\relax}
    >{\raggedright\arraybackslash}p{\dimexpr.10\linewidth-2\tabcolsep\relax}
    >{\raggedright\arraybackslash}p{\dimexpr.10\linewidth-2\tabcolsep\relax}
    >{\raggedright\arraybackslash}p{\dimexpr.10\linewidth-2\tabcolsep\relax}
    >{\raggedright\arraybackslash}p{\dimexpr.10\linewidth-2\tabcolsep\relax}
    >{\raggedright\arraybackslash}p{\dimexpr.10\linewidth-2\tabcolsep\relax}
    >{\raggedright\arraybackslash}p{\dimexpr.10\linewidth-2\tabcolsep\relax}
    >{\raggedright\arraybackslash}p{\dimexpr.08\linewidth-2\tabcolsep\relax}
    >{\raggedright\arraybackslash}p{\dimexpr.105\linewidth-2\tabcolsep\relax}
    >{\raggedright\arraybackslash}p{\dimexpr.135\linewidth-2\tabcolsep\relax}@{}}
\toprule
\textbf{System} & \textbf{Domain} & \textbf{Discipline} & \textbf{Nodes} & \textbf{Edges} & \textbf{Event} & \textbf{Target} & \textbf{Time (Days)} & \textbf{Source} & \textbf{Notes} \\
\midrule
\textbf{\textit{gwosc}} & Earth \& Physical Sciences & Cosmology &
Gravitational-\allowbreak wave detectors (H1, L1, V1, K1, G1). & Complete graph among detectors. &
GWTC event records from any GWTC catalog attributed to at least one corpus detector, including the marginal and auxiliary catalogs. & Maximum daily records $r_{\max} = 3$, $y^* = 1.386$. & 2015-09-14 to 2024-01-09 ($n = 3{,}040$). &
GWOSC event API (\ref{src:S1}--\ref{src:S6}). & Catalog articles published in 2019, 2021, 2023, and 2024. GWTC-4.0 first released 26 August 2025 and its results article was published in 2026. Fixed event cutoff 2024-01-09. \\
\addlinespace[3.5pt]
\textbf{\textit{river}} & Earth \& Physical Sciences & Hydrology &
USGS stream gauges on the Colorado River (HUC 15010001, 15010002, 15010005). & Non-crossing path among gauges. &
Peaks of discharge (parameter 00060) above the site-wise 99th percentile. & Maximum daily discharge-peak exceedances $r_{\max} = 9$, $y^* = 2.303$. & 2014-11-12 to 2023-08-01 ($n = 3{,}185$). &
USGS NWIS site and instantaneous-\allowbreak values services (\ref{src:S7}). & NWIS dataset record published 1994. API query cutoff 2024-12-31. \\
\addlinespace[3.5pt]
\textbf{\textit{auger}} & Earth \& Physical Sciences & Physics &
Pierre Auger Observatory surface-\allowbreak detector stations. & Reciprocal 6-nearest neighbors within $1.1\times$ array spacing (1,500 m and 750 m arrays). &
Surface-\allowbreak detector air-shower events. & Maximum daily air-shower events $r_{\max} = 66$, $y^* = 4.205$. & 2004-01-03 to 2018-09-01 ($n = 5{,}356$). &
Auger Open Data station map and Zenodo record 10488964 (\ref{src:S8}). & Open Data version 3 released 2024. Observations span 2004--2018. \\
\addlinespace[3.5pt]
\textbf{\textit{seismic}} & Earth \& Physical Sciences & Geology &
IRIS IU network stations. & Complete graph among stations. &
Reviewed USGS events, 2023. & Maximum daily reviewed events $r_{\max} = 1{,}129$, $y^* = 7.030$. & 2023-01-01 to 2023-12-30 ($n = 364$). &
IRIS FDSN station service (\ref{src:S9}) and USGS FDSN event service (\ref{src:S10}). & GSN dataset record published 1988. ComCat record published 2017. Event-query cutoff 2023-12-31. \\
\addlinespace[3.5pt]
\textbf{\textit{rain}} & Earth \& Physical Sciences & Meteorology &
Meteostat hourly stations in Laos. & Delaunay triangulation of station coordinates. &
Station-hours with precipitation $>1$ mm. & Maximum daily wet station-hours $r_{\max} = 46$, $y^* = 3.850$. & 2024-01-12 to 2024-03-30 ($n = 79$). &
Meteostat (\ref{src:S11}). & Mutable service accessed 1 September 2026. Query cutoff 2024-03-31. \\
\addlinespace[3.5pt]
\textbf{\textit{celegans}} & Life Sciences \& Medicine & Biology &
\textit{C. elegans} developmental stages. & Known stage-to-stage transitions (normal, dauer, and recovery pathways), entered undirected. &
Developmental transitions at published mean times. & Maximum daily developmental transitions $r_{\max} = 8$, $y^* = 2.197$. & Days 0--33 ($n = 34$). &
Cassada \& Russell (\ref{src:S12}) and Golden \& Riddle (\ref{src:S13}). & Timing studies published 1975 and 1984. Days are developmental-age indices, not calendar dates. \\
\midrule
\multicolumn{10}{r@{}}{\textit{Continued on next page}}\\
\end{tabular}
\end{minipage}}
\end{center}

\begin{landscape}
\begingroup
\scriptsize
\setlength{\tabcolsep}{2pt}
\addtocounter{table}{-1}
\renewcommand{\theHtable}{supp.1.cont}
\begin{longtable}{@{}
    >{\raggedright\arraybackslash}p{\dimexpr.08\linewidth-2\tabcolsep\relax}
    >{\raggedright\arraybackslash}p{\dimexpr.10\linewidth-2\tabcolsep\relax}
    >{\raggedright\arraybackslash}p{\dimexpr.10\linewidth-2\tabcolsep\relax}
    >{\raggedright\arraybackslash}p{\dimexpr.10\linewidth-2\tabcolsep\relax}
    >{\raggedright\arraybackslash}p{\dimexpr.10\linewidth-2\tabcolsep\relax}
    >{\raggedright\arraybackslash}p{\dimexpr.10\linewidth-2\tabcolsep\relax}
    >{\raggedright\arraybackslash}p{\dimexpr.10\linewidth-2\tabcolsep\relax}
    >{\raggedright\arraybackslash}p{\dimexpr.08\linewidth-2\tabcolsep\relax}
    >{\raggedright\arraybackslash}p{\dimexpr.105\linewidth-2\tabcolsep\relax}
    >{\raggedright\arraybackslash}p{\dimexpr.135\linewidth-2\tabcolsep\relax}@{}}
\multicolumn{10}{@{}l@{}}{\textbf{Table~\ref{tab:si-corpus}.} Corpus composition, definitions, sources, and date provenance \textit{(continued).}}\\[4pt]
\toprule
\textbf{System} & \textbf{Domain} & \textbf{Discipline} & \textbf{Nodes} & \textbf{Edges} & \textbf{Event} & \textbf{Target} & \textbf{Time (Days)} & \textbf{Source} & \textbf{Notes} \\
\midrule
\endfirsthead
\multicolumn{10}{@{}l@{}}{\textbf{Table~\ref{tab:si-corpus}.} Corpus composition, definitions, sources, and date provenance \textit{(continued).}}\\[4pt]
\toprule
\textbf{System} & \textbf{Domain} & \textbf{Discipline} & \textbf{Nodes} & \textbf{Edges} & \textbf{Event} & \textbf{Target} & \textbf{Time (Days)} & \textbf{Source} & \textbf{Notes} \\
\midrule
\endhead
\midrule
\multicolumn{10}{r@{}}{\textit{Continued on next page}}\\
\endfoot
\bottomrule
\endlastfoot
\textbf{\textit{crop}} & Life Sciences \& Medicine & Ecology &
Crops and pollinator taxa. & Observed crop--pollinator interactions. &
Daily flower-visitor census visits from primary study records. & Maximum daily census visits $r_{\max} = 1{,}266$, $y^* = 7.144$. & 2004-05-07 to 2012-05-29 ($n = 2{,}945$). &
CropPol repository, Rader et al. primary census records (\ref{src:S14}, \ref{src:S15}). & Database article published 2022. Observations span 2004--2012. \\
\addlinespace[5pt]
\textbf{\textit{chickenpox}} & Life Sciences \& Medicine & Epidemiology &
Hungarian counties. & County adjacency from the Chickenpox dataset. &
Weekly county case counts summed across counties, divided by 7 to a daily average. & Maximum daily-average cases $r_{\max} = 378$, $y^* = 5.938$. & 2005-01-03 to 2014-12-29 ($n = 3{,}648$). &
Rozemberczki et al. Chickenpox dataset (\ref{src:S16}) and UCI Hungarian chickenpox cases (\ref{src:S17}). & UCI dataset released 2021. Observations span 2005--2014. Source reports weekly totals, converted to daily averages. \\
\addlinespace[5pt]
\textbf{\textit{faers}} & Life Sciences \& Medicine & Pharmacology &
Medicinal products and MedDRA reaction terms co-reported with imatinib. & Drug--reaction co-occurrence. &
Unique FAERS case receipts. & Maximum daily case receipts $r_{\max} = 45$, $y^* = 3.829$. & 2004-01-23 to 2025-12-31 ($n = 8{,}014$). &
openFDA drug-event API, query IMATINIB (\ref{src:S18}). & Mutable API retrieved 13 March 2026. Case-receipt cutoff 2025-12-31. \\
\addlinespace[5pt]
\textbf{\textit{epilepsy}} & Life Sciences \& Medicine & Neurology &
19 scalp electrodes (10--20 system). & Anatomical neighbors on the 10--20 montage. &
Annotated seizures in CHB-MIT (chb01--chb24). & Maximum daily annotated seizures $r_{\max} = 27$, $y^* = 3.332$. & Relative recording days 0--76 ($n = 77$). &
PhysioNet CHB-MIT (\ref{src:S19}). & PhysioNet version 1.0.0 released 2010. Calendar dates are unavailable, so recording order is expressed as relative days. \\
\addlinespace[5pt]
\textbf{\textit{wiki}} & Technology \& Information & Knowledge Graphs &
Wikipedia mathematics pages. & Page--page relations from WikiMaths snapshots. &
Daily summed page activity. & Maximum daily summed page activity $r_{\max} = 1{,}323{,}743$, $y^* = 14.096$. & 2019-03-16 to 2021-03-15 ($n = 731$). &
UCI Wikipedia Math Essentials (\ref{src:S20}) and PyTorch Geometric Temporal WikiMaths (\ref{src:S16}). & UCI dataset released 2021. Activity spans 2019--2021. \\
\addlinespace[5pt]
\textbf{\textit{jodie}} & Technology \& Information & Interaction Networks &
Wikipedia users and pages. & User--page interactions. &
Interaction timestamps. & Maximum daily interactions $r_{\max} = 6{,}087$, $y^* = 8.714$. & Days 0--30 ($n = 31$). &
PyTorch Geometric JODIE, Wikipedia (\ref{src:S21}). & Dataset article published 2019. Timestamps reindexed to relative days. \\
\addlinespace[5pt]
\textbf{\textit{overflow}} & Technology \& Information & Online Forums &
Stack Overflow users and calendar days. & Complete bipartite graph between users and days. &
Comment, answer, and other timed interactions. & Maximum daily timed interactions $r_{\max} = 52{,}446$, $y^* = 10.868$. & 2008-08-01 to 2016-03-06 ($n = 2{,}775$). &
SNAP sx-stackoverflow (\ref{src:S22}). & Dataset article published 2017. Interactions span 2008--2016. \\
\addlinespace[5pt]
\textbf{\textit{email}} & Technology \& Information & Email Exchanges &
European research-\allowbreak institution email accounts and days. & Complete bipartite graph between accounts and days. &
Email timestamps. & Maximum daily emails $r_{\max} = 2{,}270$, $y^* = 7.728$. & Days 0--803 ($n = 804$). &
SNAP email-\allowbreak Eu-\allowbreak core-\allowbreak temporal (\ref{src:S22}). & Dataset article published 2017. Timestamps reindexed to relative days. \\
\addlinespace[5pt]
\textbf{\textit{college}} & Technology \& Information & Social Networks &
UC Irvine college-message users and days. & Complete bipartite graph between users and days. &
Private-message timestamps. & Maximum daily private messages $r_{\max} = 2{,}678$, $y^* = 7.893$. & 2004-04-15 to 2004-10-26 ($n = 195$). &
SNAP CollegeMsg (\ref{src:S23}). & Dataset article published 2009. Messages were recorded in 2004. \\
\addlinespace[5pt]
\textbf{\textit{federal}} & Trade \& Institutions & Government &
Awarding agencies and recipients. & Agency--\allowbreak recipient contract pairs. &
Waterfowl-\allowbreak related contract start dates. & Maximum daily contract starts $r_{\max} = 17$, $y^* = 2.890$. & 2011-01-19 to 2024-12-30 ($n = 5{,}095$). &
USAspending API, keyword waterfowl (\ref{src:S24}). & Mutable API retrieved 25 August 2026. Award-start cutoff 2024-12-31. \\
\addlinespace[5pt]
\textbf{\textit{mooc}} & Trade \& Institutions & Education &
Students and course actions. & Complete bipartite graph between students and actions. &
Student--action timestamps. & Maximum daily student actions $r_{\max} = 18{,}213$, $y^* = 9.810$. & Days 0--29 ($n = 30$). &
SNAP act-mooc (\ref{src:S21}). & Dataset article published 2019. Timestamps reindexed to relative days. \\
\addlinespace[5pt]
\textbf{\textit{amazon}} & Trade \& Institutions & Commerce &
Reviewers and book products. & Reviewer--\allowbreak product review pairs. &
Review timestamps. & Maximum daily reviews $r_{\max} = 37{,}293$, $y^* = 10.527$. & 1996-05-20 to 2014-07-23 ($n = 6{,}639$). &
SNAP Amazon product graph, Books ratings (\ref{src:S25}). & Dataset article published 2015. Reviews span 1996--2014. \\
\addlinespace[5pt]
\textbf{\textit{bitcoin}} & Trade \& Institutions & Cryptocurrency &
OTC users and integer rating values. & User--\allowbreak rating--\allowbreak user incidences over the complete Bitcoin OTC history. &
Rating timestamps. & Maximum daily ratings $r_{\max} = 319$, $y^* = 5.768$. & 2010-11-08 to 2016-01-25 ($n = 1{,}905$). &
PyTorch Geometric BitcoinOTC (\ref{src:S26}). & Dataset article published 2016. Ratings span 2010--2016. \\
\addlinespace[5pt]
\textbf{\textit{world}} & Trade \& Institutions & International Development &
World Bank lending instruments and countries. & Instrument--\allowbreak country eligibility. &
Project board-approval dates. & Maximum daily project approvals $r_{\max} = 12$, $y^* = 2.565$. & 2014-01-14 to 2024-12-20 ($n = 3{,}994$). &
World Bank projects and country APIs (\ref{src:S27}). & Mutable APIs retrieved 29 September 2026. Approval-year cutoff 2024. \\
\addlinespace[5pt]
\textbf{\textit{idling}} & Transportation \& Infrastructure & Mobility &
Halifax drive-network nodes from the unsimplified OSM graph. & Street segments (OSM drive graph, undirected). &
Vehicle-idling records. & Maximum daily idling records $r_{\max} = 732$, $y^* = 6.597$. & 2025-06-02 to 2025-09-02 ($n = 93$). &
OpenStreetMap via OSMnx, query Halifax, Canada (\ref{src:S28}, \ref{src:S29}), and local idling CSVs (\ref{src:S30}). & Data preprint first posted 2024 and revised 2025. Observations are from 2025. OSMnx article published 2025. \\
\addlinespace[5pt]
\textbf{\textit{windmill}} & Transportation \& Infrastructure & Energy &
Wind turbines. & Complete graph among turbines. &
Raw-production on/off transitions (threshold $10^{-6}$). & Maximum daily turbine transitions $r_{\max} = 7$, $y^* = 2.079$. & Days 0--727 ($n = 728$). &
PyTorch Geometric Temporal Windmill\allowbreak Output\allowbreak Large (\ref{src:S16}). & Loader article published 2021. Source supplies snapshot order rather than calendar dates. \\
\addlinespace[5pt]
\textbf{\textit{metrla}} & Transportation \& Infrastructure & Traffic &
METR-LA loop detectors. & Detector adjacency from METR-LA snapshots. &
Onset of congestion (raw speed at or below the detector-wise 1st percentile). & Maximum daily congestion onsets $r_{\max} = 675$, $y^* = 6.516$. & 2012-03-01 to 2012-06-27 ($n = 119$). &
PyTorch Geometric Temporal METR-LA (\ref{src:S16}, \ref{src:S31}). & Benchmark article published 2018 and loader article 2021. Sensor observations are from 2012. \\
\addlinespace[5pt]
\textbf{\textit{pemsbay}} & Transportation \& Infrastructure & Traffic II &
PEMS-BAY loop detectors. & Detector adjacency from PEMS-BAY snapshots. &
Onset of congestion (raw speed at or below the detector-wise 1st percentile). & Maximum daily congestion onsets $r_{\max} = 634$, $y^* = 6.454$. & 2017-01-01 to 2017-06-29 ($n = 180$). &
PyTorch Geometric Temporal PEMS-BAY (\ref{src:S16}, \ref{src:S31}). & Benchmark article published 2018 and loader article 2021. Sensor observations are from 2017. \\
\addlinespace[5pt]
\textbf{\textit{montevideo}} & Transportation \& Infrastructure & Ridership &
Montevideo bus stops. & Stop adjacency from MontevideoBus snapshots. &
Stop-hours with standardized inflow above the global 99th percentile. & Maximum daily exceedance stop-hours $r_{\max} = 256$, $y^* = 5.549$. & Days 0--29 ($n = 30$). &
PyTorch Geometric Temporal MontevideoBus (\ref{src:S16}, \ref{src:S32}). & Data recorded in October 2020. Loader article published 2021. Dates represented as relative days. \\
\end{longtable}
\par\smallskip
\begin{minipage}{\linewidth}
\footnotesize
Each row represents one N3S, with observations aggregated to $r_t$ (Eq.~\ref{eq:series}) and targets $r_{\max}$ and $y^* = \ln(1 + r_{\max})$ (Eq.~\ref{eq:maximum}). The \textbf{\textit{metrla}}, \textbf{\textit{pemsbay}}, \textbf{\textit{montevideo}}, \textbf{\textit{windmill}}, and \textbf{\textit{wiki}} systems provide complete daily series, including zero-event days. The \textbf{\textit{chickenpox}} system provides weekly county totals, summed and divided by 7, with one daily-average value per report date; the other 24 systems use daily event counts. The remaining 19 series include only days with recorded events. Windows follow native recording periods, expressed as dates or relative day indices; $n$ is the inclusive span in days, not necessarily the series length $L$. The 7 API systems (\textbf{\textit{gwosc}}, \textbf{\textit{river}}, \textbf{\textit{seismic}}, \textbf{\textit{rain}}, \textbf{\textit{faers}}, \textbf{\textit{federal}}, and \textbf{\textit{world}}) also use fixed script query dates, with end cutoffs in the source notes. Durations were not standardized, and maxima remain conditional on their windows. Observation dates differ from source release or publication dates; source notes specify versions and relative-date conventions. Additional processing conventions are provided in the supplement (\hyperref[sec:si-note-processing]{Note~S1}). Citations S1--S32 refer to the SI sources (\nameref{sec:si-sources}).
\end{minipage}
\endgroup
\end{landscape}

\clearpage
\begin{table}[H]
\centering
\footnotesize
\captionsetup{position=top,skip=12pt}
\caption{Operating rate characteristics of the corpus.}
\label{tab:si-rates}
\begin{tabularx}{\linewidth}{@{}Xlrrrrrrr@{}}
\toprule
Domain & System & $L$ & $M$ & $\bar{r}$ & $r_{\max}$ & $\bar{r}/r_{\max}$ (\%) & $y$ & $y^{*}$ \\
\midrule
Earth \& Physical Sciences & \textbf{\textit{gwosc}} & 201 & 244 & 1.21 & 3 & 40.46 & 0.79 & 1.39 \\
 & \textbf{\textit{river}} & 109 & 280 & 2.57 & 9 & 28.54 & 1.27 & 2.30 \\
 & \textbf{\textit{rain}} & 38 & 310 & 8.16 & 46 & 17.73 & 2.21 & 3.85 \\
 & \textbf{\textit{auger}} & 4{,}871 & 81{,}075 & 16.64 & 66 & 25.22 & 2.87 & 4.20 \\
 & \textbf{\textit{seismic}} & 364 & 137{,}897 & 378.84 & 1{,}129 & 33.56 & 5.94 & 7.03 \\
\addlinespace
Life Sciences \& Medicine & \textbf{\textit{celegans}} & 18 & 39 & 2.17 & 8 & 27.08 & 1.15 & 2.20 \\
 & \textbf{\textit{faers}} & 2{,}616 & 9{,}344 & 3.57 & 45 & 7.94 & 1.52 & 3.83 \\
 & \textbf{\textit{epilepsy}} & 50 & 198 & 3.96 & 27 & 14.67 & 1.60 & 3.33 \\
 & \textbf{\textit{chickenpox}} & 522 & 57{,}931 & 110.98 & 378 & 29.36 & 4.72 & 5.94 \\
 & \textbf{\textit{crop}} & 129 & 20{,}529 & 159.14 & 1{,}266 & 12.57 & 5.08 & 7.14 \\
\addlinespace
Technology \& Information & \textbf{\textit{college}} & 193 & 59{,}835 & 310.03 & 2{,}678 & 11.58 & 5.74 & 7.89 \\
 & \textbf{\textit{email}} & 526 & 332{,}334 & 631.81 & 2{,}270 & 27.83 & 6.45 & 7.73 \\
 & \textbf{\textit{jodie}} & 31 & 157{,}474 & 5{,}079.81 & 6{,}087 & 83.45 & 8.53 & 8.71 \\
 & \textbf{\textit{overflow}} & 2{,}775 & 63{,}497{,}050 & 22{,}881.82 & 52{,}446 & 43.63 & 10.04 & 10.87 \\
 & \textbf{\textit{wiki}} & 731 & 474{,}884{,}565 & 649{,}636.89 & 1{,}323{,}743 & 49.08 & 13.38 & 14.10 \\
\addlinespace
Trade \& Institutions & \textbf{\textit{federal}} & 934 & 1{,}304 & 1.40 & 17 & 8.21 & 0.87 & 2.89 \\
 & \textbf{\textit{world}} & 1{,}314 & 3{,}317 & 2.52 & 12 & 21.04 & 1.26 & 2.56 \\
 & \textbf{\textit{bitcoin}} & 1{,}769 & 35{,}592 & 20.12 & 319 & 6.31 & 3.05 & 5.77 \\
 & \textbf{\textit{amazon}} & 6{,}296 & 22{,}507{,}155 & 3{,}574.83 & 37{,}293 & 9.59 & 8.18 & 10.53 \\
 & \textbf{\textit{mooc}} & 30 & 411{,}749 & 13{,}724.97 & 18{,}213 & 75.36 & 9.53 & 9.81 \\
\addlinespace
Transportation \& Infrastructure & \textbf{\textit{windmill}} & 728 & 648 & 0.89 & 7 & 12.72 & 0.64 & 2.08 \\
 & \textbf{\textit{montevideo}} & 30 & 4{,}891 & 163.03 & 256 & 63.68 & 5.10 & 5.55 \\
 & \textbf{\textit{pemsbay}} & 180 & 40{,}670 & 225.94 & 634 & 35.64 & 5.42 & 6.45 \\
 & \textbf{\textit{metrla}} & 119 & 34{,}113 & 286.66 & 675 & 42.47 & 5.66 & 6.52 \\
 & \textbf{\textit{idling}} & 53 & 20{,}968 & 395.62 & 732 & 54.05 & 5.98 & 6.60 \\
\bottomrule
\end{tabularx}
\par\vspace{12pt}
\begin{minipage}{\linewidth}
\footnotesize
Each row is 1 of 25 systems, grouped into 5 broad domains with 5 disciplines each and ordered by expected rate within each domain. $L$ is the number of included intervals in the rate series and $M$ the total count across them (Eq.~\ref{eq:totals}), rounded to the nearest integer. The expected operating rate is $\bar{r} = M/L$ with $y = \ln(1 + \bar{r})$ (Eq.~\ref{eq:expected}), and the maximum rate is $r_{\max}$ with $y^{*} = \ln(1 + r_{\max})$ (Eq.~\ref{eq:maximum}). Rates are observations per day. $y$ is the target estimated by SCT-FAR and $y^{*}$ the target bounded by the capacity frontier. Series definitions, observation windows, and sources are specified in the corpus records (Table~\ref{tab:si-corpus}). Descriptive summaries only.
\end{minipage}
\end{table}

\clearpage
\begin{table}[H]
\centering
\footnotesize
\captionsetup{position=top,skip=12pt}
\caption{Slack decomposition and out-of-sample estimates by system.}
\label{tab:si-estimates}
\setlength{\tabcolsep}{2pt}
\begin{tabularx}{\linewidth}{@{}Xlrrrrrrrr@{}}
\toprule
 & & \multicolumn{4}{c}{Decomposition} & \multicolumn{2}{c}{Estimated $\widehat{y}$} & \multicolumn{2}{c}{Multiplicative Error} \\
\cmidrule(lr){3-6}\cmidrule(lr){7-8}\cmidrule(l){9-10}
Domain & System & $y$ & $\widehat{y}^{*}$ & $e$ & $\tilde{y}$ & SCT-FAR & Unanchored & SCT-FAR & Unanchored \\
\midrule
Earth \& Physical Sciences & \textbf{\textit{gwosc}} & 0.79 & 10.76 & 0.86 & 9.11 & 1.45 & 1.21 & 2.70 & 1.94 \\
 & \textbf{\textit{river}} & 1.27 & 10.79 & 1.16 & 8.36 & 1.89 & 3.58 & 2.20 & 13.58 \\
 & \textbf{\textit{rain}} & 2.21 & 11.68 & 1.35 & 8.11 & 1.89 & 1.69 & 1.46 & 1.84 \\
 & \textbf{\textit{auger}} & 2.87 & 12.83 & 1.65 & 8.31 & 3.05 & 4.97 & 1.21 & 8.63 \\
 & \textbf{\textit{seismic}} & 5.94 & 13.59 & 0.55 & 7.10 & 5.93 & 7.63 & 1.01 & 5.44 \\
\addlinespace
Life Sciences \& Medicine & \textbf{\textit{celegans}} & 1.15 & 10.76 & 1.08 & 8.52 & 1.78 & 2.98 & 2.26 & 8.62 \\
 & \textbf{\textit{faers}} & 1.52 & 11.07 & 1.53 & 8.01 & 1.97 & 7.09 & 1.72 & 337.21 \\
 & \textbf{\textit{epilepsy}} & 1.60 & 11.14 & 1.42 & 8.11 & 1.41 & 1.84 & 1.28 & 1.34 \\
 & \textbf{\textit{chickenpox}} & 4.72 & 14.13 & 1.25 & 8.16 & 5.06 & 5.14 & 1.41 & 1.53 \\
 & \textbf{\textit{crop}} & 5.08 & 14.45 & 1.54 & 7.84 & 4.63 & 3.27 & 1.58 & 6.26 \\
\addlinespace
Technology \& Information & \textbf{\textit{college}} & 5.74 & 13.60 & 1.81 & 6.05 & 6.11 & 6.08 & 1.45 & 1.41 \\
 & \textbf{\textit{email}} & 6.45 & 13.41 & 1.29 & 5.67 & 6.66 & 6.81 & 1.24 & 1.44 \\
 & \textbf{\textit{jodie}} & 8.53 & 12.85 & 0.31 & 4.01 & 7.75 & 9.13 & 2.19 & 1.81 \\
 & \textbf{\textit{overflow}} & 10.04 & 16.83 & 1.23 & 5.56 & 10.56 & 10.18 & 1.68 & 1.15 \\
 & \textbf{\textit{wiki}} & 13.38 & 18.59 & 0.58 & 4.62 & 12.99 & 9.87 & 1.48 & 33.64 \\
\addlinespace
Trade \& Institutions & \textbf{\textit{federal}} & 0.87 & 10.72 & 1.31 & 8.54 & 1.42 & 3.71 & 2.25 & 28.63 \\
 & \textbf{\textit{world}} & 1.26 & 11.06 & 1.38 & 8.42 & 1.43 & 3.68 & 1.26 & 15.28 \\
 & \textbf{\textit{bitcoin}} & 3.05 & 13.13 & 1.66 & 8.42 & 3.10 & 6.50 & 1.05 & 33.13 \\
 & \textbf{\textit{amazon}} & 8.18 & 18.69 & 2.07 & 8.43 & 8.13 & 8.92 & 1.06 & 2.08 \\
 & \textbf{\textit{mooc}} & 9.53 & 17.44 & 0.48 & 7.44 & 9.45 & 7.92 & 1.08 & 5.01 \\
\addlinespace
Transportation \& Infrastructure & \textbf{\textit{windmill}} & 0.64 & 10.60 & 1.84 & 8.12 & 0.35 & 0.98 & 2.12 & 1.88 \\
 & \textbf{\textit{montevideo}} & 5.10 & 13.56 & 0.66 & 7.80 & 5.31 & 5.63 & 1.23 & 1.71 \\
 & \textbf{\textit{pemsbay}} & 5.42 & 14.97 & 1.24 & 8.31 & 5.36 & 6.21 & 1.06 & 2.20 \\
 & \textbf{\textit{metrla}} & 5.66 & 14.89 & 1.05 & 8.17 & 5.75 & 6.73 & 1.09 & 2.91 \\
 & \textbf{\textit{idling}} & 5.98 & 14.81 & 0.83 & 7.99 & 6.21 & 6.58 & 1.25 & 1.82 \\
\bottomrule
\end{tabularx}
\par\vspace{12pt}
\begin{minipage}{\linewidth}
\footnotesize
Out-of-sample quantities for 25 systems under domain-level LOGO-CV, where each system is estimated by the fold that withholds its domain. $y$ is the observed log-rate (Eq.~\ref{eq:expected}), $\widehat{y}^{*}$ the frontier estimate (Eq.~\ref{eq:frontier}), $e$ the EVT statistic (Eq.~\ref{eq:evt}), and $\tilde{y} = \widehat{y}^{*} - e - y$ the utilization slack (Eq.~\ref{eq:slack}). The decomposition precedes operating rate estimation and is independent of the GLM. Estimated log-rates $\widehat{y} = \ln(1 + \widehat{r})$ and multiplicative errors $\max(\widehat{r}/\bar{r},\, \bar{r}/\widehat{r})$ are from Negative Binomial estimation using SCT-FAR (Eq.~\ref{eq:far}) and unanchored estimation. SCT-FAR denotes SCT Frontier Anchor and Unanchored denotes SCT Frontier Exclusion in the figures. Across systems, $\tilde{y}$ has a median of 8.11, a minimum of 4.01, and a maximum of 9.11 log units. Descriptive summaries only.
\end{minipage}
\end{table}

\clearpage
\begin{table}[H]
\centering
\footnotesize
\captionsetup{position=top,skip=12pt}
\caption{Prediction quality across resampling regimes, GLM estimators, and estimation regimes.}
\label{tab:si-quality}
\begin{tabularx}{\linewidth}{@{}lXlrrrrrr@{}}
\toprule
Evaluation & GLM & Estimation & CI & MAE & RMSE & GMME & $\le 2\times$ (\%) & $\le 3\times$ (\%) \\
\midrule
Domain (LOGO-CV) & Poisson & SCT-FAR & 0.98 & 0.80 & 0.93 & 2.46 & 40 & 80 \\
 & & Unanchored & 0.60 & 3.26 & 3.91 & 29.76 & 20 & 24 \\
 & Poisson-Tweedie & SCT-FAR & 0.98 & 0.32 & 0.38 & 1.47 & 76 & 100 \\
 & & Unanchored & 0.82 & 1.46 & 1.99 & 4.71 & 32 & 44 \\
 & Negative Binomial & SCT-FAR & 0.98 & 0.32 & 0.38 & 1.47 & 76 & 100 \\
 & & Unanchored & 0.85 & 1.45 & 1.95 & 4.72 & 44 & 56 \\
\addlinespace
Discipline (LOGO-CV) & Poisson & SCT-FAR & 0.97 & 0.70 & 0.84 & 2.18 & 60 & 76 \\
 & & Unanchored & 0.66 & 3.02 & 3.58 & 23.36 & 8 & 20 \\
 & Poisson-Tweedie & SCT-FAR & 0.99 & 0.27 & 0.33 & 1.41 & 84 & 100 \\
 & & Unanchored & 0.79 & 1.66 & 2.22 & 5.84 & 32 & 40 \\
 & Negative Binomial & SCT-FAR & 0.98 & 0.26 & 0.33 & 1.39 & 84 & 100 \\
 & & Unanchored & 0.81 & 1.55 & 2.09 & 5.18 & 40 & 52 \\
\addlinespace
Random ($5$-Fold-CV) & Poisson & SCT-FAR & 0.97 & 0.70 & 0.83 & 2.17 & 48 & 80 \\
 & & Unanchored & 0.67 & 2.90 & 3.36 & 20.67 & 12 & 20 \\
 & Poisson-Tweedie & SCT-FAR & 0.99 & 0.33 & 0.41 & 1.49 & 76 & 100 \\
 & & Unanchored & 0.87 & 1.49 & 1.90 & 5.07 & 16 & 44 \\
 & Negative Binomial & SCT-FAR & 0.98 & 0.35 & 0.44 & 1.51 & 76 & 96 \\
 & & Unanchored & 0.87 & 1.44 & 1.91 & 4.71 & 36 & 52 \\
\addlinespace
Random ($10$-Fold-CV) & Poisson & SCT-FAR & 0.97 & 0.78 & 0.92 & 2.38 & 52 & 64 \\
 & & Unanchored & 0.62 & 3.00 & 3.54 & 23.14 & 16 & 16 \\
 & Poisson-Tweedie & SCT-FAR & 0.98 & 0.34 & 0.41 & 1.51 & 80 & 100 \\
 & & Unanchored & 0.76 & 1.74 & 2.36 & 6.46 & 20 & 44 \\
 & Negative Binomial & SCT-FAR & 0.98 & 0.34 & 0.42 & 1.50 & 76 & 100 \\
 & & Unanchored & 0.80 & 1.56 & 2.13 & 5.29 & 32 & 52 \\
\bottomrule
\end{tabularx}
\par\vspace{12pt}
\begin{minipage}{\linewidth}
\footnotesize
Out-of-sample metrics for every combination of 4 resampling regimes, 3 GLM estimators, and 2 estimation regimes across 25 systems. Domain-level LOGO-CV withholds 1 of the 5 broad domains per fold, discipline-level LOGO-CV withholds 1 of the 25 disciplines, and $k$-Fold-CV uses a single random reshuffling with seed 42. Repeated random reshuffling enters only resampling equivalence (Table~\ref{tab:si-transfer-equivalence}). SCT-FAR denotes SCT Frontier Anchor (Eq.~\ref{eq:far}) and Unanchored denotes SCT Frontier Exclusion in the figures. CI, MAE, RMSE, and GMME are defined in the methodology (\nameref{sec:performance-metrics},~Eqs.~\ref{eq:ci}--\ref{eq:gmme}). MAE and RMSE use natural-log units. The final 2 columns report the percentage of the 25 systems whose estimated rate is within a factor of 2 or 3 of the observed rate. Penalties are selected by inner $4$-Fold-CV within each training set (\nameref{sec:resampling}). Descriptive summaries only.
\end{minipage}
\end{table}

\clearpage
\begin{table}[H]
\centering
\footnotesize
\captionsetup{position=top,skip=12pt}
\caption{Equivalence of resampling regimes to domain-level LOGO-CV.}
\label{tab:si-transfer-equivalence}
\begin{tabularx}{\linewidth}{@{}Xrrrrrr@{}}
\toprule
\multicolumn{7}{c}{\textbf{Consensus Index Equivalence}} \\
\cmidrule(lr){1-7}
Evaluation & \shortstack{Median\\$\Delta\mathrm{CI}$} & \shortstack{Rank-biserial\\$r$} & \shortstack{TOST\\$p$} & \shortstack{Holm-adj.\\$p$} & Sig. & Eq. \\
\midrule
Discipline (LOGO-CV) & $<0.01$ & 0.25 & 0.003 & 0.010 & * & Yes \\
Random ($5$-Fold-CV) & $<0.01$ & $-$0.07 & 0.004 & 0.010 & * & Yes \\
Random ($10$-Fold-CV) & $>-0.01$ & 0.17 & 0.011 & 0.011 & * & Yes \\
\midrule
\multicolumn{7}{c}{\textbf{Mean Absolute Error Equivalence}} \\
\cmidrule(lr){1-7}
Evaluation & \shortstack{Median\\$\Delta\mathrm{MAE}$} & \shortstack{Rank-biserial\\$r$} & \shortstack{TOST\\$p$} & \shortstack{Holm-adj.\\$p$} & Sig. & Eq. \\
\midrule
Discipline (LOGO-CV) & $-$0.08 & $-$0.55 & $<0.001$ & $<0.001$ & *** & Yes \\
Random ($5$-Fold-CV) & $-$0.05 & $-$0.45 & $<0.001$ & $<0.001$ & *** & Yes \\
Random ($10$-Fold-CV) & $-$0.03 & $-$0.53 & $<0.001$ & $<0.001$ & *** & Yes \\
\midrule
\multicolumn{7}{c}{\textbf{Root Mean Squared Error Equivalence}} \\
\cmidrule(lr){1-7}
Evaluation & \shortstack{Median\\$\Delta\mathrm{RMSE}$} & \shortstack{Rank-biserial\\$r$} & \shortstack{TOST\\$p$} & \shortstack{Holm-adj.\\$p$} & Sig. & Eq. \\
\midrule
Discipline (LOGO-CV) & $-$0.04 & $-$0.53 & $<0.001$ & $<0.001$ & *** & Yes \\
Random ($5$-Fold-CV) & $-$0.02 & $-$0.28 & $<0.001$ & $<0.001$ & *** & Yes \\
Random ($10$-Fold-CV) & $-$0.01 & $-$0.42 & $<0.001$ & $<0.001$ & *** & Yes \\
\midrule
\multicolumn{7}{c}{\textbf{Geometric Mean Multiplicative Error Equivalence}} \\
\cmidrule(lr){1-7}
Evaluation & \shortstack{Median\\$\Delta\mathrm{GMME}$} & \shortstack{Rank-biserial\\$r$} & \shortstack{TOST\\$p$} & \shortstack{Holm-adj.\\$p$} & Sig. & Eq. \\
\midrule
Discipline (LOGO-CV) & $-$0.15 & $-$0.55 & $<0.001$ & $<0.001$ & *** & Yes \\
Random ($5$-Fold-CV) & $-$0.12 & $-$0.47 & $<0.001$ & $<0.001$ & *** & Yes \\
Random ($10$-Fold-CV) & $-$0.08 & $-$0.53 & $<0.001$ & $<0.001$ & *** & Yes \\
\bottomrule
\end{tabularx}
\par\vspace{12pt}
\begin{minipage}{\linewidth}
\footnotesize
Paired comparisons of each resampling regime with domain-level LOGO-CV for SCT-FAR estimation. Each contrast uses 15 paired estimator-by-domain cells (3 GLM estimators $\times$ 5 broad domains), with metrics scored within each domain. Random-split metrics were averaged over 30 outer seeds (42--71) before pairing, with the inner $4$-Fold-CV seed fixed at 42; LOGO-CV regimes are deterministic. CI, MAE, RMSE, and GMME are defined in the methodology (\nameref{sec:performance-metrics},~Eqs.~\ref{eq:ci}--\ref{eq:gmme}). Shifts are medians of paired differences (comparison regime $-$ domain-level LOGO-CV), not differences of marginal medians. $<0.01$ and $>-0.01$ denote positive and negative shifts below 0.005 in magnitude. Rank-biserial $r$ uses nonzero, unshifted differences with average ranks for ties; positive values indicate larger metric values under the comparison regime. TOST uses Paired One-Sided Wilcoxon Signed-Rank Tests on $\Delta+\delta$ and $\Delta-\delta$, assuming a symmetric paired-difference distribution with location $\theta$. The nulls are $\theta\leq-\delta$ and $\theta\geq\delta$; unadjusted $p$ is the larger of the 2 one-sided values. Margins $\delta_{\mathrm{CI}} = 0.01$, $\delta_{\mathrm{MAE}} = 0.25$, $\delta_{\mathrm{RMSE}} = 0.26$, and $\delta_{\mathrm{GMME}} = 0.57$ are IQRs across the 3 GLM-level means under domain-level LOGO-CV after equal averaging across domains (with 3 values, half their range), rounded up to 2 decimals. Raw differences with magnitude $<10^{-10}$ were zeroed before shifting. Tests used \texttt{SciPy 1.16.3}, \texttt{zero\_method='wilcox'}, \texttt{method='auto'}, and \texttt{correction=False}, discarding zeros after shifting. $p_{\mathrm H}$ is Holm-adjusted across the 3 regime comparisons separately for each metric. Sig.: * $p_{\mathrm H}<0.05$, ** $<0.01$, *** $<0.001$. Eq. requires rejection of both nulls at $p_{\mathrm H}<0.05$. Shared GLM estimators, training systems, and domains make inference conditional on this dependent panel (\nameref{sec:inference}).
\end{minipage}
\end{table}

\clearpage
\begin{table}[H]
\centering
\footnotesize
\captionsetup{position=top,skip=12pt}
\caption{Target contraction across resampling regimes.}
\label{tab:si-contraction}
\begin{tabularx}{\linewidth}{@{}Xrrrrrr@{}}
\toprule
 & \multicolumn{3}{c}{Interquartile Range} & \multicolumn{3}{c}{Variance} \\
\cmidrule(lr){2-4}\cmidrule(l){5-7}
Evaluation & $y$ & $\tilde{y}$ & Contraction (\%) & $y$ & $\tilde{y}$ & Contraction (\%) \\
\midrule
Domain (LOGO-CV) & 4.46 & 0.92 & 79.40 & 11.11 & 1.67 & 84.96 \\
Discipline (LOGO-CV) & 4.46 & 0.39 & 91.20 & 11.11 & 1.07 & 90.36 \\
Random ($5$-Fold-CV) & 4.46 & 1.10 & 75.33 & 11.11 & 2.05 & 81.50 \\
Random ($10$-Fold-CV) & 4.46 & 0.69 & 84.51 & 11.11 & 1.78 & 83.97 \\
\bottomrule
\end{tabularx}
\par\vspace{12pt}
\begin{minipage}{\linewidth}
\footnotesize
Dispersion of the observed log-rate $y$ (Eq.~\ref{eq:expected}) and the utilization slack $\tilde{y}$ (Eq.~\ref{eq:slack}) across 25 systems. Each resampling regime contributes one out-of-sample frontier estimate per system, and $k$-Fold-CV uses a single random reshuffling with seed 42. The calculation precedes operating rate estimation and is independent of the GLM, so the dispersion of $y$ is identical across regimes. IQRs use linear interpolation between order statistics, and variances are population variances. Contraction (\%) is $100 \times (1 - D_{\tilde{y}} / D)$, where $D_{\tilde{y}}$ and $D$ are the dispersions of $\tilde{y}$ and $y$, and negative values would indicate increased dispersion. Descriptive summaries only.
\end{minipage}
\end{table}

\begin{table}[H]
\centering
\footnotesize
\captionsetup{position=top,skip=12pt}
\caption{Standardized coefficients of the learned utilization.}
\label{tab:si-coefficients}
\begin{tabularx}{\linewidth}{@{}l>{\raggedright\arraybackslash}Xrrrrrrr@{}}
\toprule
\multicolumn{9}{c}{\textbf{Domain-Level LOGO-CV}} \\
\cmidrule(lr){1-9}
 & & \multicolumn{2}{c}{Unanchored} & \multicolumn{2}{c}{SCT-FAR} & \multicolumn{2}{c}{Mean $\lvert \beta \rvert$} & \\
\cmidrule(lr){3-4}\cmidrule(lr){5-6}\cmidrule(lr){7-8}
GLM & Coordinate & Mean & SD & Mean & SD & Unanchored & SCT-FAR & \shortstack{Reduction\\(\%)} \\
\midrule
Poisson & Number of Edges & 0.77 & 0.24 & $-$0.05 & 0.03 & 0.77 & 0.05 & 92.85 \\
 & Degree Entropy & 0.74 & 0.55 & 0.05 & 0.10 & 0.83 & 0.11 & 87.18 \\
 & Random Walk 3rd Moment & $-$0.30 & 0.13 & 0.00 & 0.01 & 0.30 & 0.01 & 97.14 \\
 & Normalized Successive Difference & $-$0.91 & 0.22 & $-$0.03 & 0.01 & 0.91 & 0.03 & 96.57 \\
 & Coefficient of Variation & $-$1.08 & 0.54 & $-$0.27 & 0.13 & 1.08 & 0.27 & 74.89 \\
 & Trend Coefficient & 0.07 & 0.06 & $-$0.08 & 0.04 & 0.08 & 0.08 & 1.99 \\
\addlinespace
Poisson-Tweedie & Number of Edges & 1.56 & 0.21 & 0.04 & 0.10 & 1.56 & 0.09 & 94.23 \\
 & Degree Entropy & 1.26 & 0.49 & 0.09 & 0.11 & 1.26 & 0.11 & 91.16 \\
 & Random Walk 3rd Moment & $-$0.56 & 0.13 & $-$0.15 & 0.06 & 0.56 & 0.15 & 73.99 \\
 & Normalized Successive Difference & $-$1.18 & 0.26 & $-$0.22 & 0.06 & 1.18 & 0.22 & 81.28 \\
 & Coefficient of Variation & $-$1.02 & 0.29 & $-$0.38 & 0.07 & 1.02 & 0.38 & 62.28 \\
 & Trend Coefficient & $-$0.18 & 0.08 & $-$0.05 & 0.03 & 0.18 & 0.05 & 71.50 \\
\addlinespace
Negative Binomial & Number of Edges & 1.37 & 0.26 & 0.04 & 0.09 & 1.37 & 0.08 & 94.15 \\
 & Degree Entropy & 1.10 & 0.28 & 0.09 & 0.11 & 1.10 & 0.12 & 89.33 \\
 & Random Walk 3rd Moment & $-$0.58 & 0.11 & $-$0.15 & 0.07 & 0.58 & 0.15 & 74.04 \\
 & Normalized Successive Difference & $-$1.12 & 0.19 & $-$0.22 & 0.08 & 1.12 & 0.22 & 80.72 \\
 & Coefficient of Variation & $-$0.88 & 0.18 & $-$0.37 & 0.07 & 0.88 & 0.37 & 58.30 \\
 & Trend Coefficient & $-$0.17 & 0.13 & $-$0.04 & 0.02 & 0.17 & 0.04 & 74.29 \\
\midrule
\multicolumn{9}{c}{\textbf{Range of Reduction Across Resampling Regimes (\%)}} \\
\cmidrule(lr){1-9}
Evaluation & Folds & \multicolumn{2}{r}{Poisson} & \multicolumn{2}{r}{Poisson-Tweedie} & \multicolumn{2}{r}{Negative Binomial} & \\
\midrule
Domain (LOGO-CV) & 5 & \multicolumn{2}{r}{1.99 to 97.14} & \multicolumn{2}{r}{62.28 to 94.23} & \multicolumn{2}{r}{58.30 to 94.15} & \\
Discipline (LOGO-CV) & 25 & \multicolumn{2}{r}{$-$1.75 to 97.95} & \multicolumn{2}{r}{65.61 to 94.95} & \multicolumn{2}{r}{62.49 to 95.22} & \\
Random ($5$-Fold-CV) & 5 & \multicolumn{2}{r}{67.62 to 97.39} & \multicolumn{2}{r}{72.53 to 96.13} & \multicolumn{2}{r}{69.92 to 96.92} & \\
Random ($10$-Fold-CV) & 10 & \multicolumn{2}{r}{31.96 to 98.33} & \multicolumn{2}{r}{66.14 to 95.05} & \multicolumn{2}{r}{62.40 to 94.86} & \\
\bottomrule
\end{tabularx}
\par\vspace{12pt}
\begin{minipage}{\linewidth}
\footnotesize
Coefficients $\beta$ of the 6 utilization features $u'$ (Eq.~\ref{eq:learned-utilization}) from every outer fold of nested cross-validation: 5 folds for domain-level LOGO-CV and $5$-Fold-CV, 25 for discipline-level LOGO-CV, and 10 for $10$-Fold-CV. Features are signed log-transformed and standardized within each outer training set (Eq.~\ref{eq:standardize}), so coefficients are changes in the log expected rate per in-sample standard deviation. Unlike the ordinary logarithm, the signed logarithm is defined at 0 and for negative values, preserving the sign of the trend coefficient while compressing the number of edges, which spans orders of magnitude. Means and standard deviations (SD, denominator folds $-$ 1) summarize coefficients across folds and describe variation across trained estimators, not inferential uncertainty. Reduction (\%) is $100 \times (1 - \overline{\lvert \beta \rvert}_{\mathrm{A}} / \overline{\lvert \beta \rvert}_{\mathrm{U}})$, where $\overline{\lvert \beta \rvert}_{\mathrm{A}}$ and $\overline{\lvert \beta \rvert}_{\mathrm{U}}$ are mean absolute coefficients using SCT-FAR and under unanchored estimation, and negative values indicate larger magnitudes using SCT-FAR. The upper panel reports all 18 estimator-by-feature combinations under domain-level LOGO-CV. The lower panel reports the minimum and maximum reduction across the 6 features for each resampling regime and GLM. Reduction is positive in 71 of the 72 combinations of utilization features, GLM estimators, and resampling regimes. The exception is the Poisson trend coefficient under discipline-level LOGO-CV.
\end{minipage}
\end{table}

\clearpage
\begin{table}[H]
\centering
\footnotesize
\captionsetup{position=top,skip=12pt}
\caption{Graph invariant definitions, expressions, and asymptotic time complexity.}
\label{tab:si-features}
\begin{tabularx}{\linewidth}{@{}ll>{\raggedright\arraybackslash}Xll@{}}
\toprule
\textbf{Category} & \textbf{Invariant} & \textbf{Definition} & \textbf{Expression} & \textbf{Complexity} \\
\midrule
Simple & 1. Number of Nodes & Number of nodes & $n = \lvert V \rvert$ & $O(1)$ \\
 & 2. Number of Edges \ddag & Number of edges & $m = \lvert E \rvert$ & $O(1)$ \\
 & 3. Articulation Points & Vertices whose removal splits $G$ & $\lvert \{ v : \omega(G - v) > \omega(G) \} \rvert$ & $O(n+m)$ \\
 & 4. Bridges & Edges whose removal splits $G$ & $\lvert \{ uv : \omega(G - uv) > \omega(G) \} \rvert$ & $O(n+m)$ \\
\addlinespace
Cohesion & 5. Diameter & Longest shortest-path length \dag & $\max_v \operatorname{ecc}(v)$ & $O(nm)$ \\
 & 6. Radius & Smallest vertex eccentricity \dag & $\min_v \operatorname{ecc}(v)$ & $O(nm)$ \\
 & 7. Degeneracy & Largest $k$ with\newline a $k$-core & $k^{*} = \max_v k_s(v)$ & $O(n+m)$ \\
 & 8. $k$-Core Size & Vertices in the\newline core at $k^{*}$ & $\lvert \{ v : k_s(v) = k^{*} \} \rvert$ & $O(n+m)$ \\
\addlinespace
Extremal & 9. Maximum Degree & Highest vertex degree & $\max_v d_v$ & $O(n)$ \\
\addlinespace
Statistical & 10. Degree Variance & Spread of vertex\newline degrees & $n^{-1} \sum_v (d_v - \bar{d})^2$ & $O(n)$ \\
 & 11. Degree Entropy \ddag & Entropy of degree distribution & $-\sum_k p_k \ln p_k$ & $O(n)$ \\
 & 12. Joint Degree Entropy & Entropy of edge degree pairs & $-\sum_{k \le l} q_{kl} \ln q_{kl}$ & $O(m)$ \\
 & 13. Degree Skewness & Asymmetry of degree distribution & $\frac{\sqrt{n(n-1)}}{n-2}\, g_1$ & $O(n)$ \\
 & 14. Degree Kurtosis & Tail weight of degree distribution & $\frac{(n-1)[(n+1) g_2 + 6]}{(n-2)(n-3)}$ & $O(n)$ \\
 & 15. Global Clustering Coefficient & Fraction of\newline closed triples & $3 N_{\triangle} / N_{\wedge}$ & $O(n d_{\max}^2)$ \\
 & 16. Assortativity & Correlation of endpoint degrees & $\mathrm{corr}_{\{u,v\} \in E}(d_u, d_v)$ & $O(m)$ \\
\addlinespace
Spectral & 17. Normalized Laplacian 2nd Moment & Diffusion intensity & $\mathrm{tr}(\mathcal{L}^2)/n$ & $O(m)$ \\
 & 18. Normalized Laplacian 3rd Moment & Diffusion asymmetry & $\mathrm{tr}(\mathcal{L}^3)/n$ & $O(m^2)$ \\
 & 19. Random Walk 3rd Moment \ddag & Three-step recurrence & $\mathrm{tr}(P^3)/n$ & $O(m^2)$ \\
 & 20. Random Walk 4th Moment & Four-step recurrence & $\mathrm{tr}(P^4)/n$ & $O(m^2)$ \\
 & 21. Adjacency 4th Moment & Four-length walk density & $\mathrm{tr}(A^4)/n$ & $O(m^2)$ \\
\bottomrule
\end{tabularx}
\par\vspace{12pt}
\begin{minipage}{\linewidth}
\footnotesize
Admission required global graph descriptors defined solely by topology, independent of embeddings, weights, external parameters, and arbitrary thresholds, exactly and deterministically computable at corpus scale, and non-trivially variable across systems. All returned values were finite. \dag~Diameter and radius use the largest connected component; degeneracy and $k$-core size use the full graph. \ddag~Features of the utilization vector $u$ (Eq.~\ref{eq:utilization}). Spectral moments use exact trace identities without eigendecomposition; the 4 complete bipartite substrates use closed-form invariants. Here $n = \lvert V \rvert$, $m = \lvert E \rvert$, $d_v$ is vertex degree, $\bar{d}$ its mean, $\mu_j = n^{-1} \sum_v (d_v - \bar{d})^j$, $g_1 = \mu_3 / \mu_2^{3/2}$, and $g_2 = \mu_4 / \mu_2^{2} - 3$. $\omega$ counts connected components, $\operatorname{ecc}(v)$ is eccentricity in hops, $k_s(v)$ is core number, $p_k$ is the fraction of nodes of degree $k$, $q_{kl}$ is the fraction of edges with unordered endpoint degrees $\{k, l\}$, and $N_{\triangle}$ and $N_{\wedge}$ count triangles and connected triples. $A$ is the adjacency matrix, $\hat{A} = D^{-1/2} A D^{-1/2}$ over non-isolated nodes, $\mathcal{L} = I - \hat{A}$, and $P = D^{-1} A$. Isolated nodes count toward $n$ but contribute 0 to $\mathrm{tr}(\mathcal{L}^k)$. Logarithms are natural; assortativity counts both edge orientations. Undefined assortativity and clustering are 0. Degree skewness and kurtosis are 0 for equal degrees or $n < 3$ and $n < 4$, respectively. References: (\ref{src:S33}--\ref{src:S43}).
\end{minipage}
\end{table}

\clearpage
\begin{table}[H]
\centering
\footnotesize
\captionsetup{position=top,skip=12pt}
\caption{Process signature definitions, expressions, and asymptotic time complexity.}
\label{tab:si-signatures}
\begin{tabularx}{\linewidth}{@{}ll>{\raggedright\arraybackslash}Xll@{}}
\toprule
\textbf{Category} & \textbf{Signature} & \textbf{Definition} & \textbf{Expression} & \textbf{Complexity} \\
\midrule
Dependence & 1. Lag-1 Autocorrelation & Short-term sequential dependence & $\frac{\sum_{i=1}^{L-1} \tilde{r}_i \tilde{r}_{i+1}}{\sum_{i=1}^{L} \tilde{r}_i^{2}}$ & $O(L)$ \\
 & 2. Hurst Exponent & Long-range\newline dependence & $\ln(R/s) / \ln L$ & $O(L)$ \\
\addlinespace
Dispersion & 3. Coefficient of Variation \ddag & Scale-free\newline dispersion & $s / \bar{r}$ & $O(L)$ \\
 & 4. Fano Factor & Deviation from Poisson dispersion & $s^{2} / \bar{r}$ & $O(L)$ \\
\addlinespace
Volatility & 5. Normalized Successive Difference \ddag & Local temporal volatility & $\frac{1}{(L-1)\,\bar{r}} \sum_{i=1}^{L-1} \lvert r_{i+1} - r_i \rvert$ & $O(L)$ \\
\addlinespace
Trend & 6. Trend Coefficient \ddag & Systematic non-stationarity & $\mathrm{corr}(r_i, i)$ & $O(L)$ \\
\addlinespace
Asymmetry & 7. Count Skewness & Distributional asymmetry & $\frac{1}{L} \sum_{i=1}^{L} (\tilde{r}_i / s)^{3}$ & $O(L)$ \\
\bottomrule
\end{tabularx}
\par\vspace{12pt}
\begin{minipage}{\linewidth}
\footnotesize
Admission required global series descriptors defined solely by the rate series, without external parameters or arbitrary thresholds, exactly and deterministically computable, and non-trivially variable across systems. All returned values were finite. \ddag~Features of the utilization vector $u$ (Eq.~\ref{eq:utilization}), where the coefficient of variation also enters the EVT statistic (Eq.~\ref{eq:evt}). For the chronologically ordered rate series $r_1, \ldots, r_L$ (Eq.~\ref{eq:series}), $L = \lvert T \rvert$, $\bar{r}$ is the mean, $\tilde{r}_i = r_i - \bar{r}$, and $s$ is the sample standard deviation with denominator $L - 1$. Interval inclusion follows corpus definitions (Table~\ref{tab:si-corpus}); lag-1 dependence and trend index consecutive included observations, not calendar gaps. The Hurst exponent is a full-series, single-window rescaled-range estimate clipped to $[0, 1]$, with $R = \max_i Y_i - \min_i Y_i$ and cumulative sums $Y_i = \sum_{j \le i} \tilde{r}_j$. Trend is Pearson correlation with position $i$. Coefficient of variation, Fano factor, and normalized successive difference use denominator $\bar{r} + 10^{-10}$ and are 0 when $\bar{r} \le 0$. Lag-1 autocorrelation and trend are 0 for denominators $\le 10^{-10}$. Skewness is 0 when $L < 3$ or $s \le 10^{-10}$; Hurst is 0.5 when $L < 8$ or $R$ or $s$ is $\le 10^{-10}$. References: (\ref{src:S44}--\ref{src:S52}).
\end{minipage}
\end{table}

\clearpage
\begin{table}[H]
\centering
\scriptsize
\captionsetup{position=top,skip=12pt}
\caption{Component ablation and substitution under domain-level LOGO-CV.}
\label{tab:si-ablation}
\setlength{\tabcolsep}{2pt}
\begin{tabularx}{\linewidth}{@{}>{\raggedright\arraybackslash}Xrrrrr@{}}
\toprule
Formulation & \shortstack{CI\\{[95\% Interval]}} & \shortstack{MAE\\{[95\% Interval]}} & \shortstack{$\Delta\mathrm{MAE}$\\{[95\% Interval]}} & \shortstack{RMSE\\{[95\% Interval]}} & \shortstack{GMME\\{[95\% Interval]}} \\
\midrule
\multicolumn{6}{@{}l}{\textbf{Reference}} \\
SCT-FAR & 0.98 [0.94, 1.00] & 0.32 [0.23, 0.40] & --- & 0.38 [0.29, 0.46] & 1.47 [1.32, 1.65] \\
\addlinespace
\multicolumn{6}{@{}l}{\textbf{Ablation}} \\
EVT Statistic Exclusion & 0.98 [0.94, 1.00] & 0.39 [0.31, 0.49] & 0.08 [0.04, 0.12] & 0.46 [0.36, 0.55] & 1.60 [1.43, 1.80] \\
Utilization Features Exclusion & 0.97 [0.92, 0.99] & 0.60 [0.45, 0.77] & 0.28 [0.16, 0.41] & 0.73 [0.53, 0.91] & 1.99 [1.65, 2.44] \\
Frontier Anchor Only & 0.94 [0.85, 0.98] & 1.07 [0.88, 1.26] & 0.76 [0.58, 0.93] & 1.18 [1.00, 1.36] & 3.27 [2.61, 4.09] \\
Frontier Exclusion & 0.85 [0.74, 0.94] & 1.45 [0.97, 2.00] & 1.13 [0.65, 1.68] & 1.95 [1.29, 2.61] & 4.72 [2.86, 8.38] \\
\addlinespace
\multicolumn{6}{@{}l}{\textbf{Substitution}} \\
Arbitrary Ceiling & 0.88 [0.74, 0.96] & 1.38 [0.92, 1.92] & 1.06 [0.60, 1.60] & 1.87 [1.22, 2.51] & 4.38 [2.71, 7.66] \\
Feature Match Offset & 0.83 [0.75, 0.92] & 1.42 [0.91, 1.98] & 1.10 [0.58, 1.69] & 1.97 [1.34, 2.55] & 4.61 [2.72, 8.23] \\
Frontier Remap & 0.61 [0.56, 0.69] & 3.14 [2.78, 3.57] & 2.83 [2.47, 3.23] & 4.11 [3.60, 4.57] & 33.34 [23.63, 72.11] \\
\bottomrule
\end{tabularx}
\par\vspace{12pt}
\begin{minipage}{\linewidth}
\footnotesize
Negative Binomial point estimates with paired system-bootstrap intervals for SCT-FAR and 7 alternative formulations under domain-level LOGO-CV across 25 systems (\nameref{sec:ablation}; Table~\ref{tab:si-protocol}). Frontier Exclusion is unanchored estimation. $\Delta\mathrm{MAE}$ is the paired difference in MAE (alternative $-$ SCT-FAR), where positive values favor SCT-FAR. Intervals are the 2.5\% to 97.5\% quantiles across 10,000 realizations that resample the 25 systems with replacement (seed 42), shared across formulations, with estimates held fixed. Intervals for CI use the first 1,000 realizations. Frontier Remap metrics are averaged across 30 reassignments within each realization. Intervals describe variation across systems conditional on the trained estimators (\nameref{sec:inference}). Paired intervals for $\Delta\mathrm{MAE}$ exclude 0 for all 7 alternative formulations in all 3 GLM estimators. CI, MAE, RMSE, and GMME are defined in the methodology (\nameref{sec:performance-metrics},~Eqs.~\ref{eq:ci}--\ref{eq:gmme}).
\end{minipage}
\end{table}

\clearpage
\begin{table}[H]
\centering
\footnotesize
\captionsetup{position=top,skip=12pt}
\caption{Superiority of SCT-FAR over component ablations and substitutions.}
\label{tab:si-superiority}
\setlength{\tabcolsep}{2pt}
\renewcommand{\arraystretch}{1.0}
\begin{tabularx}{\linewidth}{@{}l>{\raggedright\arraybackslash}Xrrrrrr@{}}
\toprule
\multicolumn{8}{c}{\textbf{Consensus Index}} \\
\cmidrule(lr){1-8}
Category & Formulation & \shortstack{Median\\$\Delta\mathrm{CI}$} & \shortstack{Rank-biserial\\$r$} & \shortstack{One-sided\\$p$} & \shortstack{Holm-adj.\\$p$} & Sig. & Sp. \\
\midrule
Component & EVT Statistic Exclusion & $<0.01$ & 1.00 & $<0.001$ & $<0.001$ & *** & Yes \\
 & Utilization Features Exclusion & $<0.01$ & $-$0.18 & 0.738 & 0.738 &  & No \\
 & Frontier Anchor Only & 0.05 & 0.30 & 0.165 & 0.330 &  & No \\
 & Frontier Exclusion & 0.08 & 1.00 & $<0.001$ & $<0.001$ & *** & Yes \\
\addlinespace
Substitution & Arbitrary Ceiling & 0.08 & 1.00 & $<0.001$ & $<0.001$ & *** & Yes \\
 & Feature Match Offset & 0.10 & 0.98 & $<0.001$ & $<0.001$ & *** & Yes \\
 & Frontier Remap & 0.23 & 1.00 & $<0.001$ & $<0.001$ & *** & Yes \\
\midrule
\multicolumn{8}{c}{\textbf{Mean Absolute Error}} \\
\cmidrule(lr){1-8}
Category & Formulation & \shortstack{Median\\$\Delta\mathrm{MAE}$} & \shortstack{Rank-biserial\\$r$} & \shortstack{One-sided\\$p$} & \shortstack{Holm-adj.\\$p$} & Sig. & Sp. \\
\midrule
Component & EVT Statistic Exclusion & 0.11 & 0.98 & $<0.001$ & $<0.001$ & *** & Yes \\
 & Utilization Features Exclusion & 0.35 & 1.00 & $<0.001$ & $<0.001$ & *** & Yes \\
 & Frontier Anchor Only & 0.75 & 1.00 & $<0.001$ & $<0.001$ & *** & Yes \\
 & Frontier Exclusion & 1.56 & 1.00 & $<0.001$ & $<0.001$ & *** & Yes \\
\addlinespace
Substitution & Arbitrary Ceiling & 1.50 & 1.00 & $<0.001$ & $<0.001$ & *** & Yes \\
 & Feature Match Offset & 0.92 & 0.90 & $<0.001$ & $<0.001$ & *** & Yes \\
 & Frontier Remap & 2.61 & 1.00 & $<0.001$ & $<0.001$ & *** & Yes \\
\midrule
\multicolumn{8}{c}{\textbf{Root Mean Squared Error}} \\
\cmidrule(lr){1-8}
Category & Formulation & \shortstack{Median\\$\Delta\mathrm{RMSE}$} & \shortstack{Rank-biserial\\$r$} & \shortstack{One-sided\\$p$} & \shortstack{Holm-adj.\\$p$} & Sig. & Sp. \\
\midrule
Component & EVT Statistic Exclusion & 0.08 & 0.98 & $<0.001$ & $<0.001$ & *** & Yes \\
 & Utilization Features Exclusion & 0.36 & 1.00 & $<0.001$ & $<0.001$ & *** & Yes \\
 & Frontier Anchor Only & 0.84 & 1.00 & $<0.001$ & $<0.001$ & *** & Yes \\
 & Frontier Exclusion & 2.08 & 1.00 & $<0.001$ & $<0.001$ & *** & Yes \\
\addlinespace
Substitution & Arbitrary Ceiling & 1.90 & 1.00 & $<0.001$ & $<0.001$ & *** & Yes \\
 & Feature Match Offset & 1.44 & 0.95 & $<0.001$ & $<0.001$ & *** & Yes \\
 & Frontier Remap & 3.32 & 1.00 & $<0.001$ & $<0.001$ & *** & Yes \\
\midrule
\multicolumn{8}{c}{\textbf{Geometric Mean Multiplicative Error}} \\
\cmidrule(lr){1-8}
Category & Formulation & \shortstack{Median\\$\Delta\mathrm{GMME}$} & \shortstack{Rank-biserial\\$r$} & \shortstack{One-sided\\$p$} & \shortstack{Holm-adj.\\$p$} & Sig. & Sp. \\
\midrule
Component & EVT Statistic Exclusion & 0.18 & 0.98 & $<0.001$ & $<0.001$ & *** & Yes \\
 & Utilization Features Exclusion & 0.65 & 1.00 & $<0.001$ & $<0.001$ & *** & Yes \\
 & Frontier Anchor Only & 2.47 & 1.00 & $<0.001$ & $<0.001$ & *** & Yes \\
 & Frontier Exclusion & 6.60 & 1.00 & $<0.001$ & $<0.001$ & *** & Yes \\
\addlinespace
Substitution & Arbitrary Ceiling & 6.17 & 1.00 & $<0.001$ & $<0.001$ & *** & Yes \\
 & Feature Match Offset & 2.72 & 0.90 & $<0.001$ & $<0.001$ & *** & Yes \\
 & Frontier Remap & 58.82 & 1.00 & $<0.001$ & $<0.001$ & *** & Yes \\
\bottomrule
\end{tabularx}
\par\vspace{12pt}
\begin{minipage}{\linewidth}
\footnotesize
One-Sided Wilcoxon Signed-Rank Tests of SCT-FAR superiority over 7 alternative formulations under domain-level LOGO-CV (\nameref{sec:ablation}). Each contrast uses 15 paired estimator-by-domain cells (3 GLM estimators $\times$ 5 broad domains), with metrics scored within each domain from out-of-sample estimates. Frontier Remap cells average metrics across 30 reassignments after scoring. Shifts are medians of paired differences oriented such that positive values favor SCT-FAR: SCT-FAR $-$ alternative for CI, and alternative $-$ SCT-FAR for MAE, RMSE, and GMME. $<0.01$ denotes a positive shift below 0.005. Rank-biserial $r$ uses nonzero differences with average ranks for ties. Tests assess $H_0:\theta\leq0$ versus $H_1:\theta>0$, assuming a symmetric paired-difference distribution with location $\theta$. Raw differences with magnitude $<10^{-10}$ were zeroed. Tests used \texttt{SciPy 1.16.3}, \texttt{zero\_method='wilcox'}, \texttt{method='auto'}, and \texttt{correction=False}, discarding zero differences. $p$ is unadjusted; $p_{\mathrm H}$ is Holm-adjusted across the 7 alternative formulations separately for each metric. Sig.: * $p_{\mathrm H}<0.05$, ** $<0.01$, *** $<0.001$. Sp. requires $p_{\mathrm H}<0.05$ and a positive median shift, supporting superiority of SCT-FAR. Adjustment across all 4 resampling regimes is summarized separately (Table~\ref{tab:si-support}). Shared GLM estimators, training systems, and domains make inference conditional on this dependent panel (\nameref{sec:inference}).
\end{minipage}
\end{table}

\clearpage
\begin{table}[H]
\centering
\footnotesize
\captionsetup{position=top,skip=12pt}
\caption{Component ablation and substitution across resampling regimes and GLM estimators.}
\label{tab:si-ablation-complete}
\setlength{\tabcolsep}{2pt}
\begin{tabularx}{\linewidth}{@{}>{\raggedright\arraybackslash}Xrrrrrrrrrrrr@{}}
\toprule
 & \multicolumn{4}{c}{Poisson} & \multicolumn{4}{c}{Poisson-Tweedie} & \multicolumn{4}{c}{Negative Binomial} \\
\cmidrule(lr){2-5}\cmidrule(lr){6-9}\cmidrule(l){10-13}
Formulation & CI & MAE & RMSE & GMME & CI & MAE & RMSE & GMME & CI & MAE & RMSE & GMME \\
\midrule
\multicolumn{13}{@{}l}{\textbf{Domain (LOGO-CV)}} \\
SCT-FAR & 0.98 & 0.80 & 0.93 & 2.46 & 0.98 & 0.32 & 0.38 & 1.47 & 0.98 & 0.32 & 0.38 & 1.47 \\
EVT Statistic Exclusion & 0.95 & 1.02 & 1.15 & 3.07 & 0.98 & 0.40 & 0.46 & 1.62 & 0.98 & 0.39 & 0.46 & 1.60 \\
Utilization Features Exclusion & 0.95 & 1.10 & 1.26 & 3.39 & 0.98 & 0.82 & 0.95 & 2.53 & 0.97 & 0.60 & 0.73 & 1.99 \\
Frontier Anchor Only & 0.88 & 1.47 & 1.70 & 4.95 & 0.93 & 1.31 & 1.44 & 4.19 & 0.94 & 1.07 & 1.18 & 3.27 \\
Frontier Exclusion & 0.60 & 3.26 & 3.91 & 29.76 & 0.82 & 1.46 & 1.99 & 4.71 & 0.85 & 1.45 & 1.95 & 4.72 \\
Arbitrary Ceiling & 0.62 & 3.21 & 3.86 & 28.51 & 0.83 & 1.38 & 1.91 & 4.33 & 0.88 & 1.38 & 1.87 & 4.38 \\
Feature Match Offset & 0.81 & 1.54 & 2.15 & 5.17 & 0.82 & 1.46 & 2.03 & 4.79 & 0.83 & 1.42 & 1.97 & 4.61 \\
Frontier Remap & 0.55 & 3.03 & 3.97 & 34.15 & 0.63 & 2.87 & 3.78 & 25.86 & 0.61 & 3.14 & 4.11 & 33.34 \\
\addlinespace
\multicolumn{13}{@{}l}{\textbf{Discipline (LOGO-CV)}} \\
SCT-FAR & 0.97 & 0.70 & 0.84 & 2.18 & 0.99 & 0.27 & 0.33 & 1.41 & 0.98 & 0.26 & 0.33 & 1.39 \\
EVT Statistic Exclusion & 0.94 & 0.88 & 1.02 & 2.63 & 0.98 & 0.32 & 0.40 & 1.49 & 0.98 & 0.33 & 0.39 & 1.49 \\
Utilization Features Exclusion & 0.97 & 1.12 & 1.23 & 3.43 & 0.97 & 0.83 & 0.93 & 2.53 & 0.97 & 0.60 & 0.75 & 1.98 \\
Frontier Anchor Only & 0.90 & 1.43 & 1.55 & 4.71 & 0.93 & 1.32 & 1.43 & 4.23 & 0.93 & 1.07 & 1.19 & 3.25 \\
Frontier Exclusion & 0.66 & 3.02 & 3.58 & 23.36 & 0.79 & 1.66 & 2.22 & 5.84 & 0.81 & 1.55 & 2.09 & 5.18 \\
Arbitrary Ceiling & 0.67 & 3.00 & 3.52 & 22.94 & 0.80 & 1.58 & 2.17 & 5.39 & 0.81 & 1.52 & 2.05 & 5.01 \\
Feature Match Offset & 0.82 & 1.44 & 2.09 & 4.60 & 0.86 & 1.19 & 1.69 & 3.55 & 0.86 & 1.11 & 1.61 & 3.32 \\
Frontier Remap & 0.54 & 3.23 & 4.25 & 52.51 & 0.60 & 3.08 & 4.03 & 29.19 & 0.59 & 3.27 & 4.24 & 34.68 \\
\addlinespace
\multicolumn{13}{@{}l}{\textbf{Random ($5$-Fold-CV)}} \\
SCT-FAR & 0.97 & 0.70 & 0.83 & 2.17 & 0.99 & 0.33 & 0.41 & 1.49 & 0.98 & 0.35 & 0.44 & 1.51 \\
EVT Statistic Exclusion & 0.94 & 0.94 & 1.08 & 2.79 & 0.98 & 0.40 & 0.47 & 1.61 & 0.99 & 0.35 & 0.41 & 1.53 \\
Utilization Features Exclusion & 0.97 & 0.98 & 1.10 & 2.97 & 0.97 & 0.77 & 0.86 & 2.38 & 0.97 & 0.58 & 0.71 & 1.93 \\
Frontier Anchor Only & 0.88 & 1.31 & 1.51 & 4.16 & 0.94 & 1.25 & 1.34 & 3.93 & 0.94 & 1.03 & 1.13 & 3.10 \\
Frontier Exclusion & 0.67 & 2.90 & 3.36 & 20.67 & 0.87 & 1.49 & 1.90 & 5.07 & 0.87 & 1.44 & 1.91 & 4.71 \\
Arbitrary Ceiling & 0.69 & 2.88 & 3.33 & 20.28 & 0.88 & 1.42 & 1.83 & 4.69 & 0.86 & 1.38 & 1.83 & 4.40 \\
Feature Match Offset & 0.81 & 1.63 & 2.15 & 5.79 & 0.89 & 1.11 & 1.53 & 3.53 & 0.88 & 1.17 & 1.63 & 3.69 \\
Frontier Remap & 0.52 & 3.21 & 4.12 & 45.72 & 0.59 & 3.09 & 3.96 & 32.14 & 0.58 & 3.29 & 4.24 & 37.55 \\
\addlinespace
\multicolumn{13}{@{}l}{\textbf{Random ($10$-Fold-CV)}} \\
SCT-FAR & 0.97 & 0.78 & 0.92 & 2.38 & 0.98 & 0.34 & 0.41 & 1.51 & 0.98 & 0.34 & 0.42 & 1.50 \\
EVT Statistic Exclusion & 0.92 & 1.04 & 1.21 & 3.09 & 0.98 & 0.38 & 0.45 & 1.59 & 0.98 & 0.37 & 0.43 & 1.55 \\
Utilization Features Exclusion & 0.96 & 1.11 & 1.21 & 3.39 & 0.97 & 0.83 & 0.92 & 2.53 & 0.97 & 0.58 & 0.73 & 1.93 \\
Frontier Anchor Only & 0.88 & 1.43 & 1.56 & 4.72 & 0.94 & 1.32 & 1.41 & 4.24 & 0.94 & 1.05 & 1.16 & 3.18 \\
Frontier Exclusion & 0.62 & 3.00 & 3.54 & 23.14 & 0.76 & 1.74 & 2.36 & 6.46 & 0.80 & 1.56 & 2.13 & 5.29 \\
Arbitrary Ceiling & 0.63 & 2.96 & 3.47 & 22.25 & 0.79 & 1.59 & 2.19 & 5.53 & 0.82 & 1.52 & 2.08 & 5.12 \\
Feature Match Offset & 0.74 & 1.72 & 2.39 & 6.20 & 0.85 & 1.20 & 1.69 & 3.66 & 0.85 & 1.14 & 1.63 & 3.43 \\
Frontier Remap & 0.53 & 3.17 & 4.07 & 41.01 & 0.59 & 3.11 & 3.99 & 31.45 & 0.60 & 3.24 & 4.16 & 35.18 \\
\bottomrule
\end{tabularx}
\par\vspace{12pt}
\begin{minipage}{\linewidth}
\footnotesize
Out-of-sample point estimates for SCT-FAR and 7 alternative formulations across 4 resampling regimes and 3 GLM estimators (\nameref{sec:ablation}; Table~\ref{tab:si-protocol}). Component ablations remove the EVT statistic, replace the utilization features with a fitted intercept, remove both, or remove the frontier. Substitutions replace the frontier estimate with a constant ceiling at 3 times the maximum training log-maximum within each outer and inner training set, replace it with a direct estimate of the expected rate from the same 28 inputs with the EVT statistic as a coordinate and no cap, or reassign it across systems. Frontier Remap metrics are averaged across 30 reassignments after scoring. $k$-Fold-CV uses a single random reshuffling with seed 42. SCT-FAR achieves the lowest MAE in all 12 GLM-by-regime settings. The 3 substitutions are less accurate than SCT-FAR in all 4 metrics in all 12 settings. Frontier Anchor Only achieves lower MAE than Frontier Exclusion in all 12 settings. CI, MAE, RMSE, and GMME are defined in the methodology (\nameref{sec:performance-metrics},~Eqs.~\ref{eq:ci}--\ref{eq:gmme}). Descriptive summaries only.
\end{minipage}
\end{table}

\clearpage
\begin{table}[H]
\centering
\scriptsize
\captionsetup{position=top,skip=12pt}
\caption{Temporal separation across divisions, resampling regimes, and estimators.}
\label{tab:si-temporal}
\setlength{\tabcolsep}{2pt}
\begin{tabularx}{\linewidth}{@{}>{\raggedright\arraybackslash}Xlrrrrrrrrrrrr@{}}
\toprule
 & & \multicolumn{4}{c}{Poisson} & \multicolumn{4}{c}{Poisson-Tweedie} & \multicolumn{4}{c}{Negative Binomial} \\
\cmidrule(lr){3-6}\cmidrule(lr){7-10}\cmidrule(l){11-14}
Evaluation & Estimation & CI & MAE & RMSE & GMME & CI & MAE & RMSE & GMME & CI & MAE & RMSE & GMME \\
\midrule
\multicolumn{14}{@{}l}{\textbf{Prior Window 25\%}} \\
Domain (LOGO-CV) & SCT-FAR & 0.94 & 1.13 & 1.36 & 3.46 & 0.95 & 0.54 & 0.88 & 1.81 & 0.95 & 0.58 & 0.90 & 1.86 \\
 & Unanchored & 0.53 & 3.82 & 4.51 & 52.52 & 0.79 & 1.76 & 2.12 & 6.50 & 0.82 & 1.69 & 2.05 & 6.08 \\
Discipline (LOGO-CV) & SCT-FAR & 0.94 & 1.00 & 1.28 & 3.02 & 0.94 & 0.60 & 0.89 & 1.94 & 0.94 & 0.63 & 0.94 & 2.00 \\
 & Unanchored & 0.60 & 3.81 & 4.34 & 52.12 & 0.84 & 1.58 & 2.03 & 5.41 & 0.84 & 1.61 & 2.06 & 5.58 \\
Random ($5$-Fold-CV) & SCT-FAR & 0.94 & 0.99 & 1.26 & 2.98 & 0.95 & 0.60 & 0.89 & 1.98 & 0.94 & 0.64 & 0.92 & 2.04 \\
 & Unanchored & 0.54 & 3.80 & 4.35 & 51.18 & 0.85 & 1.63 & 2.03 & 5.71 & 0.84 & 1.58 & 2.01 & 5.32 \\
Random ($10$-Fold-CV) & SCT-FAR & 0.93 & 0.99 & 1.27 & 2.96 & 0.94 & 0.56 & 0.87 & 1.88 & 0.94 & 0.63 & 0.94 & 2.02 \\
 & Unanchored & 0.55 & 3.78 & 4.34 & 50.28 & 0.77 & 1.74 & 2.23 & 6.33 & 0.75 & 1.86 & 2.37 & 7.23 \\
\addlinespace
\multicolumn{14}{@{}l}{\textbf{Prior Window 50\%}} \\
Domain (LOGO-CV) & SCT-FAR & 0.95 & 0.70 & 0.94 & 2.16 & 0.96 & 0.55 & 0.79 & 1.83 & 0.95 & 0.58 & 0.81 & 1.89 \\
 & Unanchored & 0.57 & 4.05 & 4.61 & 65.97 & 0.82 & 1.52 & 1.94 & 5.02 & 0.81 & 1.51 & 1.98 & 5.00 \\
Discipline (LOGO-CV) & SCT-FAR & 0.95 & 0.73 & 0.94 & 2.19 & 0.95 & 0.57 & 0.82 & 1.86 & 0.95 & 0.60 & 0.87 & 1.93 \\
 & Unanchored & 0.64 & 4.15 & 4.43 & 72.92 & 0.81 & 1.57 & 2.00 & 5.41 & 0.80 & 1.48 & 1.97 & 4.83 \\
Random ($5$-Fold-CV) & SCT-FAR & 0.95 & 0.90 & 1.14 & 2.67 & 0.95 & 0.60 & 0.88 & 1.94 & 0.95 & 0.63 & 0.93 & 2.00 \\
 & Unanchored & 0.61 & 3.80 & 4.17 & 51.24 & 0.83 & 1.42 & 1.86 & 4.58 & 0.82 & 1.42 & 1.86 & 4.54 \\
Random ($10$-Fold-CV) & SCT-FAR & 0.95 & 0.76 & 0.94 & 2.28 & 0.95 & 0.60 & 0.82 & 1.94 & 0.95 & 0.63 & 0.88 & 2.00 \\
 & Unanchored & 0.60 & 4.04 & 4.38 & 65.28 & 0.84 & 1.48 & 1.94 & 4.83 & 0.82 & 1.45 & 1.92 & 4.71 \\
\addlinespace
\multicolumn{14}{@{}l}{\textbf{Prior Window 75\%}} \\
Domain (LOGO-CV) & SCT-FAR & 0.95 & 1.02 & 1.24 & 3.06 & 0.96 & 0.66 & 0.90 & 2.12 & 0.96 & 0.65 & 0.89 & 2.09 \\
 & Unanchored & 0.66 & 3.44 & 4.08 & 36.20 & 0.83 & 1.57 & 1.99 & 5.46 & 0.83 & 1.45 & 1.98 & 4.77 \\
Discipline (LOGO-CV) & SCT-FAR & 0.94 & 1.20 & 1.37 & 3.67 & 0.96 & 0.61 & 0.84 & 2.00 & 0.95 & 0.66 & 0.97 & 2.11 \\
 & Unanchored & 0.69 & 3.49 & 3.88 & 37.79 & 0.77 & 1.77 & 2.23 & 6.62 & 0.77 & 1.60 & 2.14 & 5.47 \\
Random ($5$-Fold-CV) & SCT-FAR & 0.95 & 1.10 & 1.32 & 3.28 & 0.95 & 0.63 & 0.91 & 2.04 & 0.96 & 0.66 & 0.97 & 2.09 \\
 & Unanchored & 0.68 & 3.48 & 3.92 & 37.31 & 0.82 & 1.52 & 1.96 & 5.11 & 0.84 & 1.47 & 1.98 & 4.73 \\
Random ($10$-Fold-CV) & SCT-FAR & 0.95 & 1.07 & 1.27 & 3.17 & 0.96 & 0.62 & 0.85 & 2.01 & 0.95 & 0.64 & 0.92 & 2.07 \\
 & Unanchored & 0.68 & 3.62 & 4.04 & 42.99 & 0.78 & 1.78 & 2.32 & 6.69 & 0.79 & 1.62 & 2.22 & 5.60 \\
\bottomrule
\end{tabularx}
\par\vspace{12pt}
\begin{minipage}{\linewidth}
\footnotesize
Out-of-sample point estimates using SCT-FAR and unanchored estimation across 3 temporal divisions, 4 resampling regimes, and 3 estimators (\nameref{sec:temporal}). For each division, the first $\lfloor \zeta L \rfloor$ chronologically ordered intervals supply the process signatures, EVT statistic, and frontier training maxima, and the remaining intervals supply the expected operating rate, with at least 3 intervals in each window. Graph invariants are static and span both windows. $k$-Fold-CV uses a single random reshuffling with seed 42. SCT-FAR is more accurate than unanchored estimation in all 4 metrics in all 36 combinations of temporal division, GLM, and resampling regime. Removing the cap (Eq.~\ref{eq:far}) and reselecting penalties changes 0 of 25 estimates in each of the 36 combinations. CI, MAE, RMSE, and GMME are defined in the methodology (\nameref{sec:performance-metrics},~Eqs.~\ref{eq:ci}--\ref{eq:gmme}). Descriptive summaries only.
\end{minipage}
\end{table}

\clearpage
\begin{table}[H]
\centering
\scriptsize
\captionsetup{position=top,skip=12pt}
\caption{Temporal separation at the primary setting.}
\label{tab:si-temporal-tests}
\setlength{\tabcolsep}{2pt}
\begin{tabularx}{\linewidth}{@{}>{\raggedright\arraybackslash}Xlrrrrrr@{}}
\toprule
\multicolumn{8}{c}{\textbf{Prediction Quality}} \\
\cmidrule(lr){1-8}
GLM & Estimation & \shortstack{CI\\{[95\% Interval]}} & \shortstack{MAE\\{[95\% Interval]}} & \shortstack{RMSE\\{[95\% Interval]}} & \shortstack{GMME\\{[95\% Interval]}} & \shortstack{$\le 2\times$\\(\%)} & \shortstack{$\le 3\times$\\(\%)} \\
\midrule
Poisson & SCT-FAR & 0.95 [0.86, 0.98] & 0.70 [0.48, 0.96] & 0.94 [0.62, 1.28] & 2.16 [1.71, 2.81] & 56 & 72 \\
  & Unanchored & 0.57 [0.43, 0.75] & 4.05 [3.16, 4.90] & 4.61 [3.83, 5.33] & 65.97 [26.06, 161.44] & 16 & 16 \\
\addlinespace
Poisson-Tweedie & SCT-FAR & 0.96 [0.89, 0.99] & 0.55 [0.34, 0.78] & 0.79 [0.50, 1.06] & 1.83 [1.46, 2.34] & 68 & 84 \\
  & Unanchored & 0.82 [0.72, 0.91] & 1.52 [1.07, 2.01] & 1.94 [1.41, 2.43] & 5.02 [3.20, 8.19] & 28 & 44 \\
\addlinespace
Negative Binomial & SCT-FAR & 0.95 [0.88, 0.99] & 0.58 [0.37, 0.82] & 0.81 [0.52, 1.09] & 1.89 [1.51, 2.43] & 68 & 84 \\
  & Unanchored & 0.81 [0.70, 0.94] & 1.51 [1.04, 2.02] & 1.98 [1.47, 2.44] & 5.00 [3.09, 8.43] & 32 & 44 \\
\addlinespace
Reference & Carry-Forward & 0.96 & 0.47 & 0.78 & 1.69 & --- & --- \\
\midrule
\multicolumn{8}{c}{\textbf{Superiority of SCT-FAR Over Unanchored Estimation}} \\
\cmidrule(lr){1-8}
Metric & & \shortstack{Median\\$\Delta$} & \shortstack{Rank-biserial\\$r$} & \shortstack{One-sided\\$p$} & \shortstack{Holm-adj.\\$p$} & Sig. & Sp. \\
\midrule
CI & & 0.11 & 0.68 & 0.009 & 0.081 &  & No \\
MAE & & 1.49 & 0.95 & $<0.001$ & 0.001 & ** & Yes \\
RMSE & & 1.56 & 0.95 & $<0.001$ & 0.001 & ** & Yes \\
GMME & & 7.89 & 0.95 & $<0.001$ & 0.001 & ** & Yes \\
\bottomrule
\end{tabularx}
\par\vspace{12pt}
\begin{minipage}{\linewidth}
\footnotesize
The primary temporal setting is the 50\% division under domain-level LOGO-CV, where the first half of each chronologically ordered series supplies the process signatures, EVT statistic, and frontier training maxima, and the second half supplies the expected operating rate (\nameref{sec:temporal}). The upper panel reports out-of-sample point estimates with paired system-bootstrap intervals, the 2.5\% to 97.5\% quantiles across 10,000 realizations that resample the 25 systems with replacement (seed 42) with estimates held fixed. Intervals for CI use the first 1,000 realizations. Paired intervals for the difference between unanchored estimation and SCT-FAR exclude 0 in all 4 metrics for all 3 estimators. Carry-Forward estimates each later rate as $\ln(1 + \bar{r}_A)$ from the expected rate of the prior window without training, and its proportions within a factor of 2 or 3 were not computed. The lower panel reports One-Sided Wilcoxon Signed-Rank Tests across 15 paired estimator-by-domain cells (3 GLM estimators $\times$ 5 broad domains), with paired differences oriented such that positive values favor SCT-FAR: SCT-FAR $-$ unanchored for CI, and unanchored $-$ SCT-FAR for MAE, RMSE, and GMME. $p$ is unadjusted; $p_{\mathrm H}$ is Holm-adjusted across all 12 combinations of temporal division and resampling regime separately for each metric (Table~\ref{tab:si-support}). Sig.: * $p_{\mathrm H}<0.05$, ** $<0.01$, *** $<0.001$. Sp. requires $p_{\mathrm H}<0.05$ and a positive median shift, supporting superiority of SCT-FAR. Tests used \texttt{SciPy 1.16.3}, \texttt{zero\_method='wilcox'}, \texttt{method='auto'}, and \texttt{correction=False}. Shared estimators, training systems, and domains make inference conditional on this dependent panel (\nameref{sec:inference}).
\end{minipage}
\end{table}

\clearpage
\begin{table}[H]
\centering
\footnotesize
\captionsetup{position=top,skip=12pt}
\caption{Statistical support across all settings.}
\label{tab:si-support}
\setlength{\tabcolsep}{3pt}
\begin{tabularx}{\linewidth}{@{}l>{\raggedright\arraybackslash}Xlrrrrrr@{}}
\toprule
Analysis & Comparison & Metric & Settings & \shortstack{Min. Median\\$\Delta$} & \shortstack{Max. Median\\$\Delta$} & Favoring & Superior & \shortstack{Max. Holm-adj.\\$p$} \\
\midrule
Component & EVT Statistic Exclusion & CI & 4 & $<0.01$ & $<0.01$ & 4 & 2 & 0.606 \\
  &  & MAE & 4 & 0.05 & 0.11 & 4 & 4 & 0.011 \\
  &  & RMSE & 4 & 0.04 & 0.08 & 4 & 4 & 0.042 \\
  &  & GMME & 4 & 0.10 & 0.18 & 4 & 4 & 0.008 \\
\addlinespace
  & Utilization Features Exclusion & CI & 4 & $<0.01$ & $<0.01$ & 4 & 0 & 1.000 \\
  &  & MAE & 4 & 0.29 & 0.45 & 4 & 4 & $<0.001$ \\
  &  & RMSE & 4 & 0.28 & 0.42 & 4 & 4 & $<0.001$ \\
  &  & GMME & 4 & 0.65 & 0.98 & 4 & 4 & $<0.001$ \\
\addlinespace
  & Frontier Anchor Only & CI & 4 & 0.05 & 0.05 & 4 & 0 & 0.826 \\
  &  & MAE & 4 & 0.75 & 0.99 & 4 & 4 & $<0.001$ \\
  &  & RMSE & 4 & 0.80 & 0.96 & 4 & 4 & $<0.001$ \\
  &  & GMME & 4 & 2.12 & 2.97 & 4 & 4 & $<0.001$ \\
\addlinespace
  & Frontier Exclusion & CI & 4 & 0.05 & 0.09 & 4 & 4 & 0.011 \\
  &  & MAE & 4 & 1.56 & 2.02 & 4 & 4 & $<0.001$ \\
  &  & RMSE & 4 & 2.03 & 2.11 & 4 & 4 & $<0.001$ \\
  &  & GMME & 4 & 6.60 & 10.00 & 4 & 4 & $<0.001$ \\
\addlinespace
Substitution & Arbitrary Ceiling & CI & 4 & 0.05 & 0.08 & 4 & 4 & 0.007 \\
  &  & MAE & 4 & 1.50 & 1.84 & 4 & 4 & $<0.001$ \\
  &  & RMSE & 4 & 1.83 & 1.97 & 4 & 4 & $<0.001$ \\
  &  & GMME & 4 & 6.17 & 8.33 & 4 & 4 & $<0.001$ \\
\addlinespace
  & Feature Match Offset & CI & 4 & 0.08 & 0.12 & 4 & 4 & 0.003 \\
  &  & MAE & 4 & 0.76 & 1.09 & 4 & 4 & 0.002 \\
  &  & RMSE & 4 & 1.14 & 1.44 & 4 & 4 & $<0.001$ \\
  &  & GMME & 4 & 1.80 & 3.17 & 4 & 4 & 0.002 \\
\addlinespace
  & Frontier Remap & CI & 4 & 0.22 & 0.24 & 4 & 4 & $<0.001$ \\
  &  & MAE & 4 & 2.58 & 2.77 & 4 & 4 & $<0.001$ \\
  &  & RMSE & 4 & 3.24 & 3.47 & 4 & 4 & $<0.001$ \\
  &  & GMME & 4 & 44.68 & 59.61 & 4 & 4 & $<0.001$ \\
\addlinespace
Temporal & Frontier Exclusion & CI & 12 & 0.04 & 0.13 & 12 & 0 & 0.253 \\
  &  & MAE & 12 & 1.35 & 1.97 & 12 & 12 & 0.002 \\
  &  & RMSE & 12 & 1.42 & 2.15 & 12 & 12 & 0.001 \\
  &  & GMME & 12 & 7.20 & 12.70 & 12 & 12 & 0.002 \\
\bottomrule
\end{tabularx}
\par\vspace{12pt}
\begin{minipage}{\linewidth}
\footnotesize
Superiority tests summarized by comparison and metric across all settings. Component and substitution rows span the 4 resampling regimes (4 settings per row), and temporal rows span 3 divisions $\times$ 4 resampling regimes (12 settings per row). Each setting tests SCT-FAR superiority across 15 paired estimator-by-domain cells (3 GLM estimators $\times$ 5 broad domains) with One-Sided Wilcoxon Signed-Rank Tests, with paired differences oriented such that positive values favor SCT-FAR. Min. and Max. Median $\Delta$ bound the setting-level medians of paired differences. $<0.01$ denotes a positive median below 0.005. Favoring counts settings with a positive median shift, and Superior counts those that also satisfy $p_{\mathrm H}<0.05$. $p_{\mathrm H}$ is Holm-adjusted across all settings and comparisons within each analysis separately for each metric, covering 28 ablation and substitution comparisons or 12 temporal comparisons, and the maximum across a row's settings is reported. Frontier Exclusion is unanchored estimation. All settings reuse the same 25 systems and are not independent replications (\nameref{sec:inference}).
\end{minipage}
\end{table}

\clearpage
\begin{table}[H]
\centering
\footnotesize
\captionsetup{position=top,skip=12pt}
\caption{Estimation, ablation, substitution, and temporal protocols and inference.}
\label{tab:si-protocol}
\begin{tabularx}{\linewidth}{@{}lll>{\raggedright\arraybackslash}Xl@{}}
\toprule
\textbf{Category} & \textbf{Formulation} & \textbf{Offset} & \textbf{Description} & \textbf{Cap} \\
\midrule
\multicolumn{5}{@{}l}{\textbf{Estimation} (TOST equivalence across resampling regimes, $\delta_{\mathrm{CI}} = 0.01$, $\delta_{\mathrm{MAE}} = 0.25$, $\delta_{\mathrm{RMSE}} = 0.26$, $\delta_{\mathrm{GMME}} = 0.57$)} \\
\midrule
Reference & SCT-FAR & $\widehat{y}^{*} - e$ & Learned utilization on 6 features $u'$ (Eq.~\ref{eq:far}) & $\widehat{y}^{*}$ \\
\midrule
\multicolumn{5}{@{}l}{\textbf{Ablation and Substitution} (one-sided superiority of SCT-FAR, Holm-adjusted)} \\
\midrule
Component & EVT Statistic Exclusion & $\widehat{y}^{*}$ & Learned utilization on $u'$ without the EVT statistic & $\widehat{y}^{*}$ \\
 & Utilization Features Exclusion & $\widehat{y}^{*} - e$ & Fitted intercept without $u'$ & $\widehat{y}^{*}$ \\
 & Frontier Anchor Only & $\widehat{y}^{*}$ & Fitted intercept without $u'$ or the EVT statistic & $\widehat{y}^{*}$ \\
 & Frontier Exclusion & None & Unanchored estimation on $u'$ & None \\
\addlinespace
Substitution & Arbitrary Ceiling & $F_{\mathrm{ceil}} - e$ & Constant $F_{\mathrm{ceil}} = 3\max_j y_j^{*}$ across training systems replaces $\widehat{y}^{*}$ & $F_{\mathrm{ceil}}$ \\
 & Feature Match Offset & $\widehat{y}_{D}$ & Direct estimate $\widehat{y}_{D}$ of $y$ from $x'$ and $z'$ at $\tau_C = \tau_R = 0.50$, with $e$ appended to $u$ & None \\
 & Frontier Remap & $\widehat{y}_{\pi(i)}^{*} - e$ & Frontier estimates reassigned across systems within each fold by $\pi$ over 30 reassignments & $\widehat{y}_{\pi(i)}^{*}$ \\
\midrule
\multicolumn{5}{@{}l}{\textbf{Temporal Separation} (one-sided superiority of SCT-FAR over unanchored estimation, Holm-adjusted)} \\
\midrule
Division & Prior Window 25\% & $\widehat{y}_A^{*} - e_A$ & First 25\% of intervals supply $z$, $e$, and frontier training maxima & $\widehat{y}_A^{*}$ \\
 & Prior Window 50\% & $\widehat{y}_A^{*} - e_A$ & First 50\% of intervals supply $z$, $e$, and frontier training maxima & $\widehat{y}_A^{*}$ \\
 & Prior Window 75\% & $\widehat{y}_A^{*} - e_A$ & First 75\% of intervals supply $z$, $e$, and frontier training maxima & $\widehat{y}_A^{*}$ \\
\addlinespace
Reference & Carry-Forward & None & Later rate estimated as $\ln(1 + \bar{r}_A)$ without training & None \\
\bottomrule
\end{tabularx}
\par\vspace{12pt}
\begin{minipage}{\linewidth}
\footnotesize
All formulations use the original training folds, 3 estimators, 4 resampling regimes, and nested penalty selection from $\lambda \in \{1, 2, 5, 10\}$ by inner $4$-Fold-CV (\nameref{sec:utilization}). Offsets enter the logarithmic link with unit coefficient, and the cap is the upper limit placed on $\ln \widehat{r}$ (\nameref{sec:far}). $\widehat{y}^{*}$ is the frontier estimate (Eq.~\ref{eq:frontier}), out-of-sample for withheld and inner validation systems and in-sample for training systems, and $e$ the EVT statistic (Eq.~\ref{eq:evt}). Frontier Exclusion is unanchored estimation, which is also evaluated in every temporal division. The arbitrary ceiling is computed separately within each outer and inner training set. Feature Match Offset trains the two-stage formulation on the same 21 graph invariants and 7 process signatures to target $y$, and appends the EVT statistic to $u$ as a 7th coordinate prior to standardization. Frontier Remap reassigns estimates within each outer and inner fold from a generator with seed 42: training systems exchange estimates by a uniform derangement, each withheld or inner validation system receives the estimate of another system in the same fold drawn uniformly, and each system retains its own $e$ and $u'$. Temporal divisions require at least 3 intervals in each window and hold graph invariants static, where subscript $A$ denotes quantities computed from the prior window. The 50\% division under domain-level LOGO-CV is the primary temporal setting. Inference uses the 15 paired estimator-by-domain cells (3 GLM estimators $\times$ 5 broad domains); metric aggregation, margins, and Holm comparison sets are specified across test summaries (Tables~\ref{tab:si-transfer-equivalence}, \ref{tab:si-superiority}, \ref{tab:si-temporal-tests}, and \ref{tab:si-support}).
\end{minipage}
\end{table}
\clearpage

\subsection*{Note S1: Corpus Processing Conventions}
\phantomsection
\label{sec:si-note-processing}
The \textbf{\textit{federal}} series excluded awards with non-positive amounts or start dates outside 2011-01-01 to 2024-12-31. Zero speeds were treated as missing in the \textbf{\textit{metrla}} series (8.1\% of readings) and as readings in the \textbf{\textit{pemsbay}} series (0.003\% of readings). The \textbf{\textit{montevideo}} series excluded the first 4 hours lost to loader lag as well as the final 20 hours of the 744-hour source that did not complete a day. The \textbf{\textit{auger}} series excluded 80 records that repeated an event identifier and GPS timestamp within or across the source summary tables.

GPS timestamps in the \textbf{\textit{auger}} and \textbf{\textit{gwosc}} series were converted to UTC without leap-second correction. Applying it would have moved 19 \textbf{\textit{auger}} events and no \textbf{\textit{gwosc}} events to another day. The \textbf{\textit{crop}} network retained 12 nodes and 30 edges from studies whose visits were missing dates. Identical matches of country names to lending metadata left 23 regional aggregates and spelling variants isolated in the \textbf{\textit{world}} network.

\clearpage
\subsection*{Note S2: Count-Based GLM Estimation}
\phantomsection
\label{sec:si-note-estimation}
Let $o$ denote the offset, $\eta = o + \beta_0 + \beta^{\top}u'$ the linear predictor, and $\mu = \exp(\eta)$ the fitted mean across $n$ training systems (Eqs.~\ref{eq:learned-utilization}--\ref{eq:far}). All 3 estimators minimized a scaled loss with the penalty $(\lambda/2n)\lVert\beta\rVert_2^2$ and an unpenalized intercept. Linear predictors were clipped to $[-15, 25]$ during training, and estimated log-rates were clipped to $[-12, 20]$ before exponentiation. Expected rates were floored at $10^{-10}$. The intercept and coefficients were initialized by ridge regression of $\ln \bar{r} - o$ on $u'$ with penalty $\max(\lambda, 1)$. L-BFGS-B used analytical gradients and default tolerances (\ref{src:S53}).

\textbf{Poisson} estimation used $\eta + \ln L$ as the linear predictor of the total count $M$. The loss was the mean of $\exp(\eta + \ln L) - M(\eta + \ln L)$ across training systems, divided by the mean training count, which was floored at 1.

\textbf{Negative Binomial} estimation used the log-likelihood of the expected rate $\bar{r}$ with mean $\mu$ and dispersion $\alpha$:
\begin{equation*}
\ell(\bar{r};\, \mu, \alpha) \;=\; \ln\Gamma(\bar{r} + \alpha^{-1}) - \ln\Gamma(\alpha^{-1}) - \ln\Gamma(\bar{r} + 1) - \alpha^{-1}\ln(1 + \alpha\mu) + \bar{r}\,\ln\frac{\alpha\mu}{1 + \alpha\mu}
\end{equation*}
The loss was the mean negative log-likelihood multiplied by $\alpha$. The dispersion minimized the mean negative log-likelihood at the current fitted means by bounded scalar minimization on $[10^{-3}, 10]$ (\ref{src:S54}).

\textbf{Poisson-Tweedie} estimation used the variance function $V(\mu) = \mu + \phi\mu^{p}$ with $p = 1.75$ and the unit deviance:
\begin{equation*}
d(\bar{r}, \mu) \;=\; 2\int_{\ln \mu}^{\ln \bar{r}} \frac{\bar{r} - \exp(v)}{1 + \phi\, \exp[(p - 1)v]}\, dv
\end{equation*}
evaluated by 16-node Gauss-Legendre quadrature (\ref{src:S55}). The loss was the mean of $d/2$ divided by the mean working weight $\bar{r}/(1 + \phi\bar{r}^{\,p-1})$. The dispersion maximized the mean saddlepoint log-density $-\tfrac{1}{2}\ln[2\pi V(\bar{r})] - \tfrac{1}{2}d(\bar{r}, \mu)$ at the current fitted means by bounded scalar minimization on $[10^{-3}, 10]$ (\ref{src:S56}, \ref{src:S57}).

For the 2 overdispersed estimators, dispersion and coefficient updates alternated for 3 iterations from the ridge initialization. Penalty selection scored each $\lambda$ by the mean absolute difference between $\ln \bar{r}$ and $\ln \widehat{r}$ across inner validation systems, averaged across the 4 inner folds. Formulations with a cap applied it before scoring. Ties were resolved in favor of the smaller penalty.

\clearpage
\subsection*{SI References}
\phantomsection
\label{sec:si-sources}
\footnotesize
\begin{enumerate}[label={S\arabic*.},ref=S\arabic*,leftmargin=2.8em,itemsep=0.6em]
\item \label{src:S1} M.~Vallisneri, J.~Kanner, R.~Williams, A.~Weinstein, B.~Stephens, The {LIGO} Open Science Center. \emph{J. Phys. Conf. Ser.} \textbf{610}, 012021 (2015).
\item \label{src:S2} B.~P. Abbott \emph{et~al.}, GWTC-1: A gravitational-wave transient catalog of compact binary mergers observed by LIGO and Virgo during the first and second observing runs. \emph{Phys. Rev. X} \textbf{9}, 031040 (2019).
\item \label{src:S3} R.~Abbott \emph{et~al.}, GWTC-2: Compact binary coalescences observed by LIGO and Virgo during the first half of the third observing run. \emph{Phys. Rev. X} \textbf{11}, 021053 (2021).
\item \label{src:S4} R.~Abbott \emph{et~al.}, GWTC-2.1: Deep extended catalog of compact binary coalescences observed by LIGO and Virgo during the first half of the third observing run. \emph{Phys. Rev. D} \textbf{109}, 022001 (2024).
\item \label{src:S5} R.~Abbott \emph{et~al.}, GWTC-3: Compact binary coalescences observed by LIGO and Virgo during the second part of the third observing run. \emph{Phys. Rev. X} \textbf{13}, 041039 (2023).
\item \label{src:S6} LIGO Scientific Collaboration, Virgo Collaboration, KAGRA Collaboration, GWTC-4.0 Data Release Documentation. Gravitational Wave Open Science Center. \url{https://doi.org/10.7935/aes8-px89}. Deposited 2025.
\item \label{src:S7} U.S. Geological Survey, USGS Water Data for the Nation. \url{https://doi.org/10.5066/F7P55KJN}. Deposited 1994.
\item \label{src:S8} Pierre Auger Collaboration, Pierre Auger Observatory Open Data, version 3. Zenodo. \url{https://doi.org/10.5281/zenodo.10488964}. Deposited 2024.
\item \label{src:S9} Albuquerque Seismological Laboratory/USGS, Global Seismograph Network (GSN - IRIS/USGS). International Federation of Digital Seismograph Networks. \url{https://doi.org/10.7914/SN/IU}. Deposited 1988.
\item \label{src:S10} U.S. Geological Survey, Advanced National Seismic System (ANSS) Comprehensive Catalog. \url{https://doi.org/10.5066/F7MS3QZH}. Deposited 2017.
\item \label{src:S11} Meteostat, Meteostat weather and climate database (2026). \url{https://meteostat.net}. Accessed 1 September 2026.
\item \label{src:S12} R.~C. Cassada, R.~L. Russell, The dauerlarva, a post-embryonic developmental variant of the nematode \emph{Caenorhabditis elegans}. \emph{Dev. Biol.} \textbf{46}, 326--342 (1975).
\item \label{src:S13} J.~W. Golden, D.~L. Riddle, The \emph{Caenorhabditis elegans} dauer larva: Developmental effects of pheromone, food, and temperature. \emph{Dev. Biol.} \textbf{102}, 368--378 (1984).
\item \label{src:S14} A.~Allen-Perkins \emph{et~al.}, CropPol: A dynamic, open and global database on crop pollination. \emph{Ecology} \textbf{103}, e3614 (2022).
\item \label{src:S15} R.~Rader \emph{et~al.}, Non-bee insects are important contributors to global crop pollination. \emph{Proc. Natl. Acad. Sci. U.S.A.} \textbf{113}, 146--151 (2016).
\item \label{src:S16} B.~Rozemberczki \emph{et~al.}, ``{PyTorch Geometric Temporal}: Spatiotemporal signal processing with neural machine learning models'' in \emph{Proceedings of the 30th ACM International Conference on Information and Knowledge Management} (2021), pp.~4564--4573.
\item \label{src:S17} UCI Machine Learning Repository, Hungarian Chickenpox Cases. \url{https://doi.org/10.24432/C5103B}. Deposited 2021.
\item \label{src:S18} U.S. Food and Drug Administration, openFDA Drug Event API (2026). \url{https://open.fda.gov/apis/drug/event/}. Accessed 13 March 2026.
\item \label{src:S19} J.~Guttag, CHB-MIT Scalp EEG Database, version 1.0.0. PhysioNet. \url{https://doi.org/10.13026/C2K01R}. Deposited 2010.
\item \label{src:S20} UCI Machine Learning Repository, Wikipedia Math Essentials. \url{https://doi.org/10.24432/C5V32F}. Deposited 2021.
\item \label{src:S21} S.~Kumar, X.~Zhang, J.~Leskovec, ``Predicting dynamic embedding trajectory in temporal interaction networks'' in \emph{Proceedings of the 25th ACM SIGKDD International Conference on Knowledge Discovery and Data Mining} (2019), pp.~1269--1278.
\item \label{src:S22} A.~Paranjape, A.~R. Benson, J.~Leskovec, ``Motifs in temporal networks'' in \emph{Proceedings of the 10th ACM International Conference on Web Search and Data Mining} (2017), pp.~601--610.
\item \label{src:S23} P.~Panzarasa, T.~Opsahl, K.~M. Carley, Patterns and dynamics of users' behavior and interaction: Network analysis of an online community. \emph{J. Am. Soc. Inf. Sci. Technol.} \textbf{60}, 911--932 (2009).
\item \label{src:S24} U.S. Department of the Treasury, USAspending API (2026). \url{https://api.usaspending.gov/}. Accessed 25 August 2026.
\item \label{src:S25} J.~McAuley, C.~Targett, Q.~Shi, A.~van~den Hengel, ``Image-based recommendations on styles and substitutes'' in \emph{Proceedings of the 38th International ACM SIGIR Conference on Research and Development in Information Retrieval} (2015), pp.~43--52.
\item \label{src:S26} S.~Kumar, F.~Spezzano, V.~S. Subrahmanian, C.~Faloutsos, ``Edge weight prediction in weighted signed networks'' in \emph{Proceedings of the IEEE 16th International Conference on Data Mining} (2016), pp.~221--230.
\item \label{src:S27} World Bank, Projects \& Operations API and Country API (2026). \url{https://search.worldbank.org/api/v2/projects} and \url{https://api.worldbank.org/v2/country}. Accessed 29 September 2026.
\item \label{src:S28} OpenStreetMap contributors, OpenStreetMap (2025). \url{https://www.openstreetmap.org}. Accessed 10 November 2025.
\item \label{src:S29} G.~Boeing, Modeling and analyzing urban networks and amenities with OSMnx. \emph{Geogr. Anal.} \textbf{57}, 567--577 (2025).
\item \label{src:S30} N.~Kunz, H.~O. Gao, Global geolocated realtime data of interfleet urban transit bus idling. \emph{arXiv} [Preprint] (2024). \url{https://doi.org/10.48550/arXiv.2403.03489} (Accessed 23 November 2026).
\item \label{src:S31} Y.~Li, R.~Yu, C.~Shahabi, Y.~Liu, ``Diffusion convolutional recurrent neural network: Data-driven traffic forecasting'' in \emph{International Conference on Learning Representations} (2018).
\item \label{src:S32} Government of Uruguay, National Open Data Catalog (2026). \url{https://catalogodatos.gub.uy/}. Accessed 1 September 2026.
\item \label{src:S33} D.~J. Watts, S.~H. Strogatz, Collective dynamics of small-world networks. \emph{Nature} \textbf{393}, 440--442 (1998).
\item \label{src:S34} M.~E.~J. Newman, Assortative mixing in networks. \emph{Phys. Rev. Lett.} \textbf{89}, 208701 (2002).
\item \label{src:S35} S.~B. Seidman, Network structure and minimum degree. \emph{Soc. Networks} \textbf{5}, 269--287 (1983).
\item \label{src:S36} D.~W. Matula, L.~L. Beck, Smallest-last ordering and clustering and graph coloring algorithms. \emph{J. ACM} \textbf{30}, 417--427 (1983).
\item \label{src:S37} F.~R.~K. Chung, \emph{Spectral Graph Theory} (American Mathematical Society, 1997).
\item \label{src:S38} E.~Estrada, D.~J. Higham, Network properties revealed through matrix functions. \emph{SIAM Rev.} \textbf{52}, 696--714 (2010).
\item \label{src:S39} M.~Dehmer, A.~Mowshowitz, A history of graph entropy measures. \emph{Inf. Sci.} \textbf{181}, 57--78 (2011).
\item \label{src:S40} S.~N. Dorogovtsev, J.~F.~F. Mendes, Evolution of networks. \emph{Adv. Phys.} \textbf{51}, 1079--1187 (2002).
\item \label{src:S41} C.~E. Shannon, A mathematical theory of communication. \emph{Bell Syst. Tech. J.} \textbf{27}, 379--423 (1948).
\item \label{src:S42} J.~D. Noh, H.~Rieger, Random walks on complex networks. \emph{Phys. Rev. Lett.} \textbf{92}, 118701 (2004).
\item \label{src:S43} P.~Van~Mieghem, \emph{Graph Spectra for Complex Networks} (Cambridge University Press, 2010).
\item \label{src:S44} H.~E. Hurst, Long-term storage capacity of reservoirs. \emph{Trans. Am. Soc. Civ. Eng.} \textbf{116}, 770--799 (1951).
\item \label{src:S45} B.~B. Mandelbrot, J.~R. Wallis, Robustness of the rescaled range {R/S} in the measurement of noncyclic long run statistical dependence. \emph{Water Resour. Res.} \textbf{5}, 967--988 (1969).
\item \label{src:S46} U.~Fano, Ionization yield of radiations. {II}. {The} fluctuations of the number of ions. \emph{Phys. Rev.} \textbf{72}, 26--29 (1947).
\item \label{src:S47} B.~D. Fulcher, N.~S. Jones, Highly comparative feature-based time-series classification. \emph{IEEE Trans. Knowl. Data Eng.} \textbf{26}, 3026--3037 (2014).
\item \label{src:S48} C.~H. Lubba \emph{et~al.}, catch22: Canonical time-series characteristics. \emph{Data Min. Knowl. Discov.} \textbf{33}, 1821--1852 (2019).
\item \label{src:S49} C.-K. Peng \emph{et~al.}, Mosaic organization of {DNA} nucleotides. \emph{Phys. Rev. E} \textbf{49}, 1685--1689 (1994).
\item \label{src:S50} K.~Hu, P.~{\relax Ch}. Ivanov, Z.~Chen, P.~Carpena, H.~E. Stanley, Effect of trends on detrended fluctuation analysis. \emph{Phys. Rev. E} \textbf{64}, 011114 (2001).
\item \label{src:S51} K.-I. Goh, A.-L. Barabási, Burstiness and memory in complex systems. \emph{Europhys. Lett.} \textbf{81}, 48002 (2008).
\item \label{src:S52} A.-L. Barabási, The origin of bursts and heavy tails in human dynamics. \emph{Nature} \textbf{435}, 207--211 (2005).
\item \label{src:S53} R.~H. Byrd, P.~Lu, J.~Nocedal, C.~Zhu, A limited memory algorithm for bound constrained optimization. \emph{SIAM J. Sci. Comput.} \textbf{16}, 1190--1208 (1995).
\item \label{src:S54} R.~P. Brent, \emph{Algorithms for Minimization Without Derivatives} (Prentice-Hall, 1973).
\item \label{src:S55} G.~H. Golub, J.~H. Welsch, Calculation of {Gauss} quadrature rules. \emph{Math. Comput.} \textbf{23}, 221--230 (1969).
\item \label{src:S56} H.~E. Daniels, Saddlepoint approximations in statistics. \emph{Ann. Math. Stat.} \textbf{25}, 631--650 (1954).
\item \label{src:S57} J.~A. Nelder, D.~Pregibon, An extended quasi-likelihood function. \emph{Biometrika} \textbf{74}, 221--232 (1987).
\end{enumerate}

\endgroup
\end{document}